\documentclass[10pt,conference]{IEEEtran}
\usepackage{cite}
\usepackage{amsmath,amssymb,amsfonts}
\usepackage{algorithmic}
\usepackage{graphicx}
\usepackage{textcomp}
\usepackage{xcolor}
\usepackage[hyphens]{url}
\usepackage{fancyhdr}
\usepackage{siunitx}
\usepackage[most]{tcolorbox}
\usepackage{booktabs}
\usepackage{multirow}
\usepackage{hyperref}
\usepackage{balance}
\usepackage{marvosym}

\newcommand{\hpcayear}{2027}

\title{Reviving Persistent Memory in the AI Era: Characterization and Guidelines for CXL-PCM}

\def\hpcacameraready{} 

\newcommand\hpcaauthors{Yanjing Wang\textsuperscript{$\dagger$}\quad Lizhou Wu\textsuperscript{\Letter $\dagger$}\quad Hanzhi Xun\textsuperscript{$\dagger$}\quad Yang Ou\textsuperscript{$\dagger$}\quad Zicong Wang\textsuperscript{$\dagger$}\quad Dezun Dong\textsuperscript{$\dagger$}\quad \\ Wei Chen\textsuperscript{$\dagger$}\quad Zhiguang Chen\textsuperscript{$\S$}\quad Yinjin Fu\textsuperscript{$\S$} \quad Mingche Lai\textsuperscript{$\dagger$}\quad Nong Xiao\textsuperscript{\Letter $\S$$\dagger$}}

\newcommand\hpcaaffiliation{
\textsuperscript{$\dagger$}College of Computer Science and Technology, National University of Defense Technology, China \\
\textsuperscript{$\S$}School of Computer Science and Engineering, Sun Yat-sen University, China}

\newcommand\hpcaemail{\{wangyanjing, lizhou.wu\}@nudt.edu.cn, xiaon6@mail.sysu.edu.cn}

\author{
  \ifdefined\hpcacameraready
    \IEEEauthorblockN{\hpcaauthors{}}
      \IEEEauthorblockA{
        \hpcaaffiliation{} \\
        \hpcaemail{}
      }
  \else
    \IEEEauthorblockN{\normalsize{HPCA \hpcayear{} Submission
      \textbf{\#\hpcasubmissionnumber{}}} \\
      \IEEEauthorblockA{
        Confidential Draft \\
        Do NOT Distribute!!
      }
    }
  \fi 
}

\fancypagestyle{camerareadyfirstpage}{%
  \fancyhead{}
  
  \fancyhead[C]{
    \ifdefined\aeopen
    \parbox[][12mm][t]{13.5cm}{\hpcayear{} IEEE International Symposium on High-Performance Computer Architecture (HPCA)}    
    \else
      \ifdefined\aereviewed
      \parbox[][12mm][t]{13.5cm}{\hpcayear{} IEEE International Symposium on High-Performance Computer Architecture (HPCA)}
      \else
      \ifdefined\aereproduced
      \parbox[][12mm][t]{13.5cm}{\hpcayear{} IEEE International Symposium on High-Performance Computer Architecture (HPCA)}
      \else
      \parbox[][0mm][t]{13.5cm}{\hpcayear{} IEEE International Symposium on High-Performance Computer Architecture (HPCA)}
    \fi 
    \fi 
    \fi 
    \ifdefined\aeopen 
      \includegraphics[width=12mm,height=12mm]{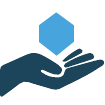}
    \fi 
    \ifdefined\aereviewed
      \includegraphics[width=12mm,height=12mm]{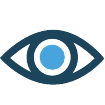}
    \fi 
    \ifdefined\aereproduced
      \includegraphics[width=12mm,height=12mm]{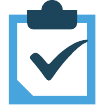}
    \fi
  }
  \fancyfoot[C]{}
}
\begin{document}
\maketitle

\ifdefined\hpcacameraready 
  \thispagestyle{camerareadyfirstpage}
  \pagestyle{empty}
\else
  \thispagestyle{plain}
  \pagestyle{plain}
\fi

\newcommand{\hpcaheight}{0mm}
\ifdefined\eaopen
\renewcommand{\hpcaheight}{12mm}
\fi

\makeatletter
\renewcommand{\@makefntext}[1]{\noindent #1} 
\makeatother

\footnotetext{\textsuperscript{\Letter}Co-corresponding author.}


\newcommand{\figplaceholder}[2][1.15in]{%
  \fbox{\parbox[c][#1][c]{0.92\columnwidth}{\centering\small #2}}}

\newtcolorbox{findingbox}{
  breakable,
  colback=gray!5,
  colframe=black!80,
  boxrule=0.3pt,
  arc=1mm,
  left=2pt,
  right=2pt,
  top=2pt,
  bottom=2pt,
  before skip=4pt,
  after skip=4pt
}

\newcommand{\finding}[2]{%
  \begin{findingbox}
  \noindent\textbf{Finding #1.} #2
  \end{findingbox}
}

\newcommand{\takeaway}[2]{%
  \begin{findingbox}
  \noindent\textbf{Takeaway #1.} #2
  \end{findingbox}
}

\begin{abstract}

Modern applications demand a memory tier that simultaneously offers large capacity, high speed, low cost, and persistence. Intel Optane has already demonstrated the unique value of persistent memory (PMem) as storage-class memory between DRAM and SSD. Meanwhile, compute express link (CXL) has emerged as a cache-coherent interconnect that decouples memory from compute; it enables diverse memory media in a CXL memory pool, opening a new architectural path for PMem. However, migrating non-volatile memories from DDR to CXL fundamentally changes the access path, controller design, and persistence boundary; the resulting performance characteristics, software assumptions, and application positioning all require re-examination on real hardware.
This paper presents an in-depth characterization of a real CXL-PCM device, with comparisons to DDR-DRAM, DDR-PCM (Optane), and CXL-DRAM. We reveal key characteristics in access granularity, latency composition, and bandwidth scalability arising from the interplay between CXL interconnect and PCM medium properties. We find that CXL fundamentally alters persist-barrier overhead, invalidating several Optane-oriented programming assumptions. We evaluate CXL-PCM across three representative scenarios: persistent applications designed for Optane, HPC and cloud applications under CXL-oriented tiered memory management, and LLM inference with KV cache offloading in the AI era. Finally, we develop a cost-per-effective-GB model that quantifies the cost-efficiency boundary of CXL-PCM and identifies workloads which benefit most from the unique combination of large capacity, low cost, and non-volatility of CXL-PCM.

\end{abstract}

\section{Introduction}
\label{sec:introduction}
Modern data-intensive applications such as AI/ML and big data analytics are increasingly demanding larger and faster memory. LLM inference generates KV caches that can reach tens of terabytes~\cite{infinigen,mooncake}; search engines, recommendation systems, and RAG pipelines frequently query billion-scale vector indices~\cite{rag1,rag2}. Apart from the insufficient memory capacity and bandwidth supplied by a single computing node, the volatility of DRAM-based main memory further forces applications to maintain persistent copies on slower storage (SSD/HDD), incurring significant data movement overhead and risking data loss and inconsistency upon crashes~\cite{crash_consistency,nvram}.
 These challenges highlight the urgent need for a new memory tier that simultaneously provides large capacity, high speed, low cost, and data persistence.

To this end, the industry has pursued this goal through advances in both memory medium and interconnect technology. Among emerging non-volatile media, \textit{phase-change memory} (PCM) provides a decent trade-off between density, power, performance, and system-level practicality, and it remains the most suitable candidate for PMem~\cite{pcm_medium}. The most representative commodity product is Intel Optane PMem~\cite{optane1,optane2}, whose 3D-XPoint medium is considered a variant of PCM~\cite{optane_pcm1,optane_pcm2,optane_pcm3}. Optane demonstrated the value of PMem as \textit{storage-class memory} (SCM) between DRAM and SSD and enabled a rich body of persistent software research~\cite{optane_index1,optane_db1,optane_hpc1}. Nevertheless, it also exposed the system-level shortcomings of PCM: lower performance than DRAM, read/write asymmetry,  and an internal access granularity of \SI{256}{\byte} leading to write amplification at small or random writes~\cite{optane_empirical,optane_buffer,optane_understand,optane_permabench}. Despite the eventual discontinuation of Optane product families due to their closed ecosystem and tight DDR coupling, the unique value of PMem itself has never diminished.

On the interconnect side, the scaling of traditional DDR memory systems is constrained by slot count, board routing complexity, and power budget, making DDR infeasible for large-scale memory expansion. As an alternative, CXL has emerged as a cache-coherent interconnect that decouples memory from compute and enables flexible memory expansion, pooling, and sharing~\cite{cxl_spec,pond,cohet}. The first wave of CXL memory solutions focuses on CXL-DRAM and its efficient usage for tiered memory \cite{demystifying_type3,Systematic_scale}, followed by CXL-SSD, such as Samsung CMM-H \cite{cmm-h1,cmm-h2} for larger and cheaper memory in recent years. Nevertheless, CXL-DRAM remains costly and lacks persistence~\cite{cxl_introduction,pond,against_cxl}, whereas CXL-SSD suffers from coarse-grained access, high latency, and limited endurance, making it unsuitable for memory-semantic workloads~\cite{cmm-h1,cmm-h2}. Recently, CXL-PMem expanders have been reported in a limited-scale production deployment on the Alibaba Cloud Panjiu AL128 supernode~\cite{AliSCM1,AliSCM2,cPMEM}, providing early system-level evidence that CXL-PMem can serve as a practical SCM tier between DRAM and SSD.

Nevertheless, three critical knowledge gaps remain before CXL-PMem can be widely deployed and efficiently utilized. First, moving PMem from DDR to CXL simultaneously changes the access path, controller design, and persistence boundary, yet how these changes affect access behavior and persistence overhead remains poorly understood.
Second, the application-level implications of CXL-PMem remain unclear, including the portability of persistent software designed for Optane, the effectiveness of tiered memory policies such as TPP \cite{tpp} designed for CXL-DRAM, and its suitability for emerging AI applications. Third, the cost-performance positioning of CXL-PMem relative to CXL-DRAM and CXL-SSD remains undefined, leaving unclear which workloads best exploit its large capacity, low per-GB cost, and byte-addressable persistence.

This paper addresses these gaps through an in-depth study of a real CXL-PCM device and structured comparisons with DDR-DRAM, DDR-PCM (Optane), and CXL-DRAM. We summarize the relevant architectural, medium, and implementation factors for each observed behavior, distinguishing generalizable guidance from device-specific observations.
Our measurements show that CXL-PCM access latency combines the costs of the CXL link and PCM medium. PCM read/write asymmetry is pronounced, masking the full-duplex advantage of the CXL link under mixed traffic. Our CXL-PCM device exposes a \SI{128}{\byte} internal write granularity (half that of DDR-PCM), yielding lower write amplification. It also exhibits more stable bandwidth scaling under high concurrency and lower sensitivity to access patterns (sequential vs. random) than DDR-PCM.
We further show that CXL changes the cost structure of persist barriers: dense flushes and fences incur severe cross-link overhead, and the performance role of explicit flushes reverses between DDR-PCM and CXL-PCM. 

On the application front, we evaluate CXL-PCM across three representative scenarios. Persistent key-value stores designed for DDR-PCM run on CXL-PCM without modification at comparable or higher throughput, while persist policies require device-aware reconsideration. Across eight HPC and cloud workloads, CXL-PCM is unsuitable as a sole memory tier but recovers up to 82.2\% of DDR-DRAM performance under TPP-managed tiering. For LLM inference, CXL-PCM serves as a cost-efficient active KV cache tier that, under a fixed procurement budget, sustains the highest active request concurrency at acceptable throughput. As a persistent prefix store, it enables fast recovery across power cycles, achieving 2.49$\times$ and 3.18$\times$ speedups over GPU recomputation and SSD reload, respectively. Finally, we develop a cost-per-effective-GB model that jointly captures the performance and cost of the above applications and quantifies the cost-efficiency advantage of CXL-PCM across workloads. To our knowledge, this is the first comprehensive study establishing software design guidelines and cost-performance characteristics for CXL-PCM persistent memory.

In summary, this paper makes the following contributions.
\begin{itemize}
    \item We present an in-depth performance characterization of a real CXL-PCM device through $2{\times}2$ comparisons (DDR/CXL $\times$ DRAM/PCM) to quantify access behavior and persist barrier overhead (\S\ref{sec:characterization}); we also distill practical guidelines for CXL-based PMem systems (\S\ref{sec:guidelines}).
    \item We evaluate CXL-PCM across three representative application scenarios: persistent key-value stores migrated from DDR-PCM (\S\ref{sec:persistent_apps}), HPC and cloud applications under TPP-managed tiered placement (\S\ref{sec:volatile_apps}), and LLM inference with KV cache offloading (\S\ref{sec:llm}), demonstrating CXL-PCM's unique suitability where large capacity, low cost, and non-volatility are jointly required. 
    \item We develop a cost-per-effective-GB model that quantifies the cost-efficiency boundary of CXL-PCM (\S\ref{sec:cost_model}).
\end{itemize}

\begin{figure}[t]
\centering
\includegraphics[width=0.43\textwidth]{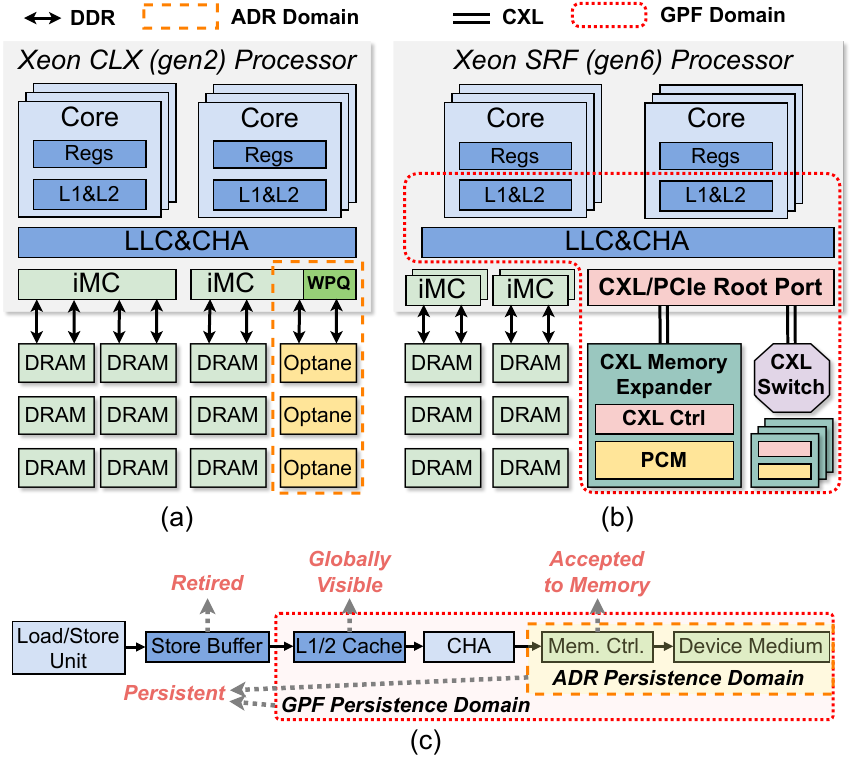}
\caption{Persistent memory system architectures with (a) traditional Optane (DDR-PCM), (b) emerging CXL-PCM, and (c) store completion semantics and persistence domains.}
\label{fig:optane_CXL}
\vspace{-5pt}
\end{figure}

\section{Background and Motivation}
\subsection{Persistent Memory}
\label{sec:background_pmem}
Persistent memory (PMem) combines byte addressability with data persistence, filling the huge gap between volatile main memory and block-addressable storage as a new SCM layer. Intel Optane PMem~\cite{optane1,optane2}, whose 3D-XPoint medium has been identified as a PCM variant through reverse engineering~\cite{optane_pcm1,optane_pcm2,optane_pcm3}, is the most representative commercial PMem product; we refer to it as \textit{DDR-PCM} throughout this paper. As shown in Fig.~\ref{fig:optane_CXL}a, Intel introduced in-built PMem support starting with the Cascade Lake (CLX) generation. These DDR-PCM DIMMs reside on the DDR memory bus alongside traditional DRAM DIMMs and are together controlled by the processor's \textit{integrated memory controller} (iMC). This allows the CPU to directly access persistent data through load/store instructions at cacheline granularity.

The persistence guarantee of PMem depends on the \emph{persistence domain}, which defines the boundary within which data can survive a power failure. On CLX platforms, the persistence domain is established by asynchronous DRAM refresh (ADR). During a power loss, the system automatically flushes data in the write pending queues (WPQs) of iMCs back to PMem, but CPU caches remain outside the domain~\cite{ADR}. To retain data in caches, software must manually use non-temporal store (\texttt{ntstore}) to bypass caches or flush dirty cachelines using instructions such as \texttt{clflush}, \texttt{clflushopt}, or \texttt{clwb}~\cite{clwb}, and enforce ordering with \texttt{sfence}~\cite{sfence}. Among these, \texttt{clwb} writes back a dirty cacheline to the persistence domain while retaining it in the cache, and is used as the representative flush instruction throughout this paper. The combination of these flush instructions or \texttt{ntstore} followed by \texttt{sfence} is referred to as a \emph{persist barrier} \cite{persist_barrier}. eADR extends the persistence domain to all CPU caches, eliminating explicit flushes, while \texttt{sfence} is still required for ordering~\cite{optane2}.

As shown in Fig.~\ref{fig:optane_CXL}c, we distinguish four semantics of store completion: \emph{retired}, when the store instruction retires but its data may still reside in the store buffer; \emph{globally visible}, when its value is visible to other cores through cache coherence; \emph{accepted to memory}, when the data has been written back from or bypassed CPU caches (via \texttt{ntstore}) and accepted by the memory subsystem; and \emph{persistent}, when the data reaches the platform's persistence domain. Persistence depends on platform protection and does not require media programming to be completed.

\subsection{CXL for Memory Expansion}
\label{sec:cxl_expansion}
Compute express link (CXL) is a cache-coherent interconnect built on the PCIe physical layer \cite{cxl_spec}. Memory expansion through the CXL.mem sub-protocol is a key use case, in which the host performs load/store operations to access a CXL memory expander, known as a CXL type-3 device. Intel Xeon processors have supported CXL memory expanders since Sapphire Rapids (SPR). As shown in Fig.~\ref{fig:optane_CXL}b, CXL memory expanders connect to the host processor through CXL links and can be removed or added flexibly. With CXL switches, the host can perform memory expansion, pooling, and sharing via a CXL fabric. A key property of CXL type-3 devices is the decoupling of the frontend interconnect and the backend memory medium, which means the backend can be volatile DRAM, non-volatile PCM, MRAM, or even NAND Flash. This paper focuses on a CXL memory expander with a PCM backend, referred to as CXL-PCM. 

CXL2.0 introduces a native hardware persistence mechanism called Global Persistent Flush (GPF)~\cite{cxl_spec}, supported on Intel Xeon~6 processors, including Granite Rapids (GNR) and Sierra Forest (SRF)~\cite{6thxeon_cxl2}. The persistence-domain coverage of GPF depends on platform power protection: extending coverage to CPU caches requires sufficient platform-level stored energy, analogous to the distinction between ADR and eADR~\cite{cxl_gpf,eADR}. GPF operates in two phases: Phase~1 flushes dirty data from covered caches, and Phase~2 drains device-internal volatile write buffers to persistent memory media. GPF is not invoked by individual stores or \texttt{sfence} during normal execution; it automatically flushes pending data from the persistence domain to persistent media upon power failure.
\S\ref{sec:persistency_overhead} evaluates how this shift in the persistence model affects performance and software design.

\subsection{Why CXL-PCM?}

\textbf{Why SCM in the AI era?} AI services demand large-capacity memory; e.g., LLM inference generates KV caches reaching tens of terabytes~\cite{infinigen,mooncake}. Scaling DRAM alone is constrained by CPU pin count, routing complexity, and thermal budget. Moreover, surging DRAM prices further raise expansion costs (German DDR5 prices reached 4.1$\times$ their July 2025 level by March 2026)~\cite{3dcenter_memory_price_index_2026}. SSDs provide cheap capacity but cannot meet the fine-grained, low-latency, high-endurance access demands of AI applications. This creates a clear need for a byte-addressable SCM tier between DRAM and SSD.

\textbf{Why CXL-PCM as SCM?} CXL-DRAM remains volatile and costly at large capacity, while CXL-SSD is constrained by block access and NAND-level latency. CXL-PCM fills this gap by combining non-volatility, higher density than DRAM, byte addressability, and access latency far below NAND Flash. Among emerging non-volatile media, PCM has already been endorsed by practical system-level experience and a mature software stack through Intel Optane.

\textbf{Why does memory persistence matter?} Conventional storage hierarchies require maintaining both an in-memory serving copy and a storage-side persistent copy, with frequent synchronization to ensure data consistency, imposing significant performance overhead. For example, checkpointing is critical for fault tolerance in AI training, but checkpoint-related overhead can account for up to 43\% of total training time at scale~\cite{AI_Checkpoint1,AI_Checkpoint2}. 
In LLM serving, prefix KV caches for shared system prompts or per-user conversation histories must be recomputed or reloaded from persistent storage after every power failure, with overhead growing proportionally with prefix length~\cite{prefix1,mooncake}. Persistent memory eliminates both penalties by making the serving copy directly durable.

\section{Evaluation Setup}
\label{sec:eval_setup}

\subsection{Testbed Configurations}

\begin{table}[t]
  \centering
  \caption{Server and memory device configurations.}
  \label{table:system_configs}
  \small
  \resizebox{0.49\textwidth}{!}{
    \begin{tabular}{l l}
      \toprule
      \multicolumn{2}{l}{\textit{Host Server Platforms}} \\
      \midrule
      \textbf{Optane Server}
        & 2$\times$ Xeon Gold 5218 (CLX), 16 cores/socket, \\
        & \SI{22}{\mega\byte} LLC/socket, DDR4-2667 6-channel/socket \\[3pt]
      \textbf{SPR-CXL Server}
        & 2$\times$ Xeon Platinum 8468V (SPR), 48 cores/socket, \\
        & \SI{97.5}{\mega\byte} LLC/socket, DDR5-4800 1-channel/socket \\[3pt]
      \textbf{SRF-CXL Server}
        & 2$\times$ Xeon 6780E (SRF), 144 cores/socket, \\
        & \SI{108}{\mega\byte} LLC/socket, DDR5-4800 1-channel/socket \\[3pt]
        \textbf{OS Kernel}
          & Linux v6.6 (modified) for all servers; \\
          & v5.13 with the TPP patch for tiered-memory tests \\
      \textbf{GPU}
        & 1$\times$H100 (80GB), PCIe 5.0$\times$16 \\
      \textbf{SSD}
        & 2$\times$ 3.84 TB Intel D3-S4520, SATA 3.2 \\
      \midrule
      \multicolumn{2}{l}{\textit{Memory Devices Under Test}} \\
    \end{tabular}
  }

  \resizebox{0.49\textwidth}{!}{
    \begin{tabular}{l c c c c}
      \toprule
       & \textbf{DDR-DRAM} & \textbf{DDR-PCM} & \textbf{CXL-DRAM} & \textbf{CXL-PCM} \\
      \midrule
      Medium        & DRAM    & 3D-XPoint (PCM) & DRAM  & PCM \\
      Interconnect    & DDR5-4800    & DDR4-2667    & CXL2.0$\times$8 & CXL2.0$\times$8 \\
      Interface BW & 38.4 GB/s & 21.3 GB/s & 32 GB/s/dir. & 32 GB/s/dir. \\
      Capacity     & \SI{32}{\giga\byte}   & \SI{256}{\giga\byte}   & \SI{256}{\giga\byte}             & \SI{128}{\giga\byte} \\
      Product      & Samsung   & Optane PMem 100 & Samsung CMM-D & ASIC \\
      \bottomrule
    \end{tabular}
  }
\end{table}

\textbf{Host servers.} Table~\ref{table:system_configs} summarizes our testbed configurations. We used three different dual-socket servers with Intel Xeon processors. An Optane server \cite{2ndXeon}, which supports ADR, was used to evaluate DDR-PCM. Two CXL-capable servers with different processor generations, SPR \cite{4thXeon} and SRF \cite{6thXeon}, were used to evaluate CXL memory expanders. The SRF-CXL server supports CXL2.0 and GPF with vendor-confirmed platform-level stored energy that extends the persistence domain to CPU caches; we used this server for the persist-barrier experiments in \S\ref{sec:persistency_overhead} and the persistent applications in \S\ref{sec:persistent_apps}. All three servers ran Linux kernel v6.6, except for the tiered-memory experiments in \S\ref{sec:volatile_apps}, which use v5.13 with the original TPP patch~\cite{tpp}. We extended the NUMA interleaving allocation policy to enable per-page weighted interleaving for aggregate bandwidth experiments. On the SRF-CXL system, we further modified the CXL driver to expose CXL-PCM as persistent memory (i.e., configured as \textit{fsdax} or \textit{devdax}~\cite{cxl_software}).
To ensure consistent and predictable performance, we disabled hardware prefetchers and hyper-threading (not supported on SRF), and fixed the CPU frequency at 2.4~GHz across all three servers.

\begin{figure}[t]
\centering
\includegraphics[width=0.43\textwidth]{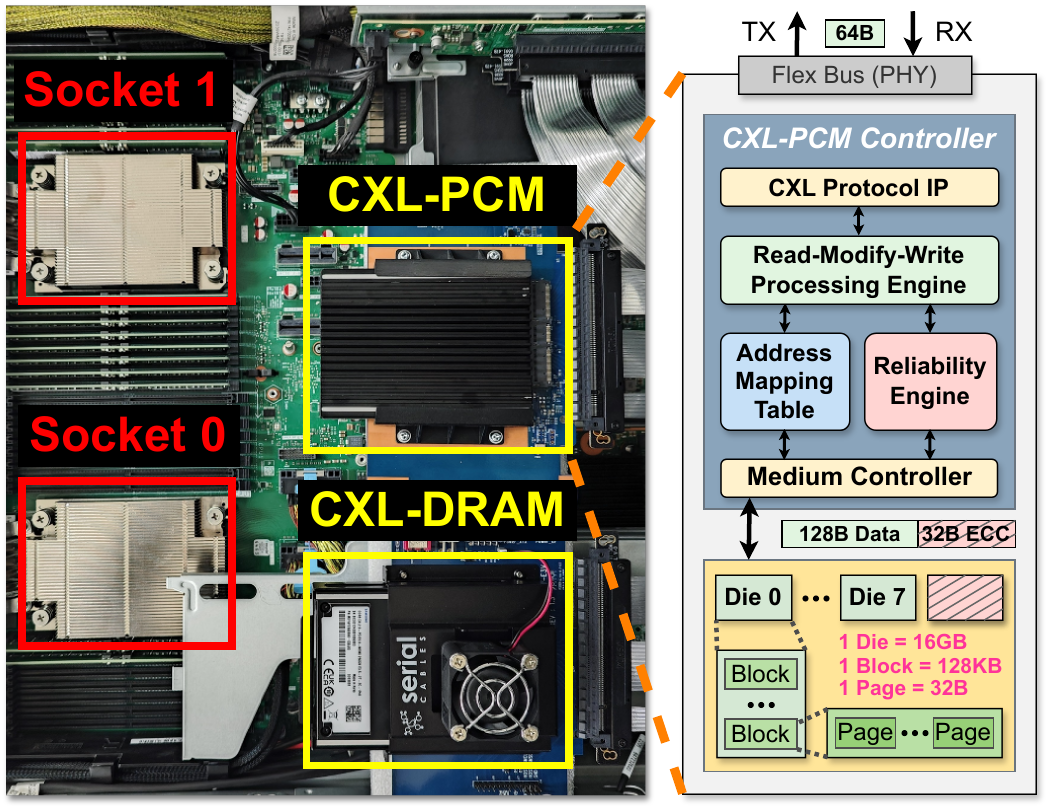}
\caption{Top view of the SPR-CXL server testbed with CXL-DRAM and CXL-PCM installed.}
\label{fig:hardware_testbed}
\vspace{-10pt}
\end{figure}

\textbf{Memory devices.} We compared four memory devices spanning two memory interconnects and two memory media: DDR-DRAM, DDR-PCM, CXL-DRAM, and CXL-PCM. DDR-DRAM uses a single memory channel for a fair comparison. DDR-PCM is a \SI{256}{\giga\byte} Intel Optane PMem 100-Series DIMM, configured in non-interleaved \textit{App Direct} mode on the Optane Server and exposed as a CPU-less NUMA node via devdax-to-system-ram conversion. CXL-DRAM is a \SI{256}{\giga\byte} Samsung CMM-D expander~\cite{samsung_cmmd} connected via CXL2.0$\times$8. CXL-PCM is an ASIC-based CXL type-3 device (\SI{128}{\giga\byte}) connected via CXL2.0$\times$8. Unless otherwise noted, DDR-DRAM and the two CXL devices were evaluated on the SPR-CXL server (Fig.~\ref{fig:hardware_testbed}). Both CXL devices are exposed as CPU-less NUMA nodes with the same load/store interface as DDR-DRAM and DDR-PCM. For persistent application experiments \S\ref{sec:persistent_apps}, both DDR-PCM and CXL-PCM were configured in \textit{fsdax} mode with a DAX-enabled ext4 file system.

\textbf{CXL-PCM internal organization.} As shown in Fig.~\ref{fig:hardware_testbed}, the CXL-PCM device consists of a frontend controller and backend PCM chips. Within the controller, the CXL protocol IP decapsulates/encapsulates CXL request/response packets exchanged with the host. The read-modify-write (RMW) processing engine schedules read and write requests, aligning  host packets (\SI{64}{\byte}) to the device-internal access granularity (\SI{128}{\byte}) through write combining and RMW operations.
This design balances write amplification penalty against error-correction overhead to optimize both performance and cost efficiency.
The address mapping table stores host-to-device address mapping entries along with per-block endurance counters.
The reliability engine implements medium-specific ECC, wear-leveling, and write-disturbance algorithms to mitigate PCM endurance limitations ($10^6$--$10^9$); these combined techniques greatly extend the lifetime of our CXL-PCM device, making it sufficient for persistent memory service \cite{Endurance1,Endurance2}. The medium controller interfaces directly with the backend PCM chips. The PCM chip is organized hierarchically into dies (\SI{16}{\giga\byte}), blocks (\SI{128}{\kilo\byte}), and pages (\SI{32}{\byte}), with every four data dies paired with an ECC parity die.

\subsection{Microbenchmark: PMBench}
We developed PMBench by extending Mess~\cite{mess} with fine-grained control over access granularity, read/write ratios, access patterns (sequential and random), and write instruction combinations (\texttt{store}, \texttt{ntstore}, \texttt{store+clwb}). Core traffic generation routines are implemented in assembly to prevent compiler optimizations from altering access behavior. Bandwidth measurements sample uncore hardware counters via the performance counter monitor~\cite{pcm} at both the memory controller and CXL link levels. PMBench additionally includes a pointer-chasing latency probe, a granularity-probing kernel for detecting device-internal write unit, and persistence-oriented write kernels for quantifying flush and fence overhead. We will open-source PMBench to support reproducible characterization of future CXL-PMem devices.

\section{Performance Characterization of CXL-PCM}
\label{sec:characterization}
This section characterizes CXL-PCM across access granularity, latency, bandwidth, and persist-barrier overhead, with DDR-DRAM, DDR-PCM, and CXL-DRAM as references. These measurements quantify the behavior of the evaluated CXL-PCM device and inform software design. Since DDR-PCM/CXL-PCM comparisons change the host, interconnect, and device simultaneously, they capture end-to-end system behavior without isolating individual component contributions. Table~\ref{tab:characteristic_categorization} summarizes the applicability of each finding, distinguishing generalizable software guidance from device-specific characteristics that require probing.

\subsection{Device Access Granularity}
\label{sec:granularity}

On DDR-PCM, the \SI{256}{\byte} internal access granularity is a key factor for access performance and software design, since sub-\SI{256}{\byte} stores trigger RMW operations and cause write amplification~\cite{intel_opt_manual}. Under CXL, this write granularity instead becomes a controller design choice that varies across devices (e.g., our CXL-PCM uses a \SI{128}{\byte} internal unit). We therefore add a granularity-probing kernel to PMBench that determines this unit from the host side, so that future CXL-PMem devices can be characterized directly rather than inheriting the assumptions of existing devices. The kernel sweeps write sizes and start offsets so that each combination triggers a varying number of RMW operations, and measures the per-region write latency. All write operations employ AVX-512 \texttt{ntstore} instructions to bypass CPU caches.

\begin{figure}[t]
\centering
\includegraphics[width=0.46\textwidth]{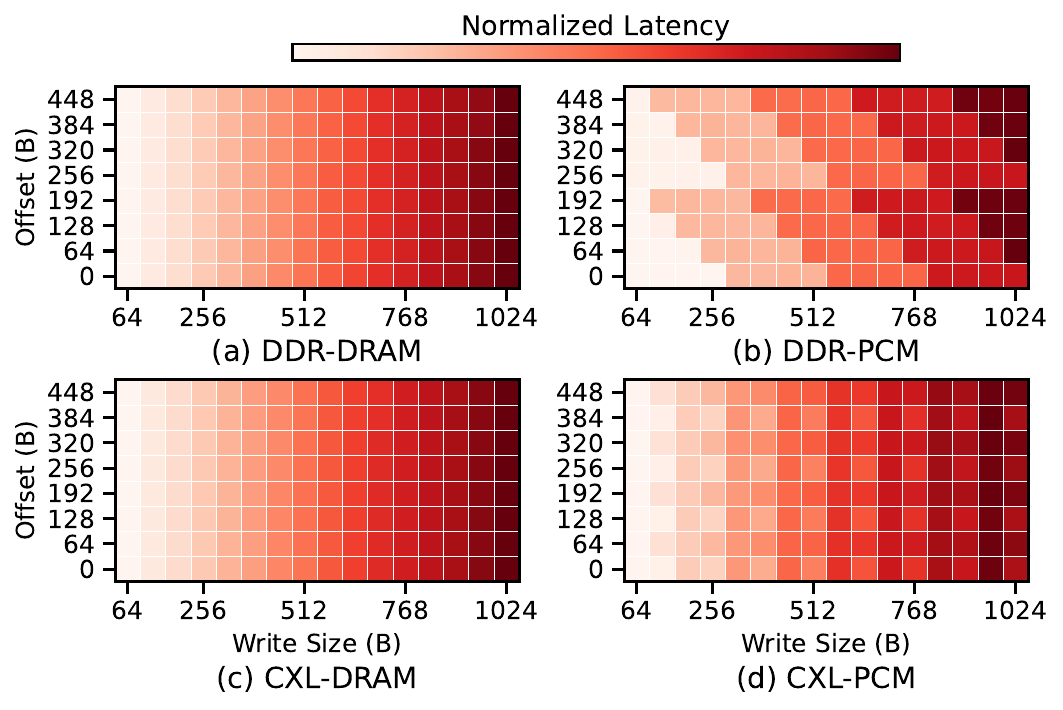}
\vspace{-10pt}
\caption{Device access granularity heatmaps for all four memory devices. Darker regions indicate higher latency.}
\label{fig:granularity}
\vspace{-10pt}
\end{figure}

Fig.~\ref{fig:granularity} presents the results as heatmaps for all four devices.
DDR-DRAM and CXL-DRAM exhibit uniform latency when writes are aligned to \SI{64}{\byte} boundaries, consistent with the standard cacheline granularity of DRAM. DDR-PCM displays a staircase-like latency pattern in \SI{256}{\byte} increments. Writes that trigger the same number of RMW operations within a \SI{256}{\byte}-aligned block result in nearly identical latency, whereas crossing an additional block boundary causes a distinct latency step. CXL-PCM instead displays a grid-like pattern in a \SI{128}{\byte} unit, and the offset axis follows the same logic: writes aligned to \SI{128}{\byte} boundaries overwrite the target block at lower latency, while unaligned writes trigger RMW and incur higher latency.

\finding{1}{Our CXL-PCM uses a \SI{128}{\byte} write granularity, half of the \SI{256}{\byte} granularity of DDR-PCM, resulting in less internal write amplification under small writes. Persistent software targeting future CXL-PMem devices should probe this unit rather than inherit the Optane \SI{256}{\byte} assumption.}

\subsection{Latency}
\label{sec:latency}

\subsubsection{Idle Latency}
\label{sec:idle_latency}

\begin{figure}[t]
\centering
\includegraphics[width=0.47\textwidth]{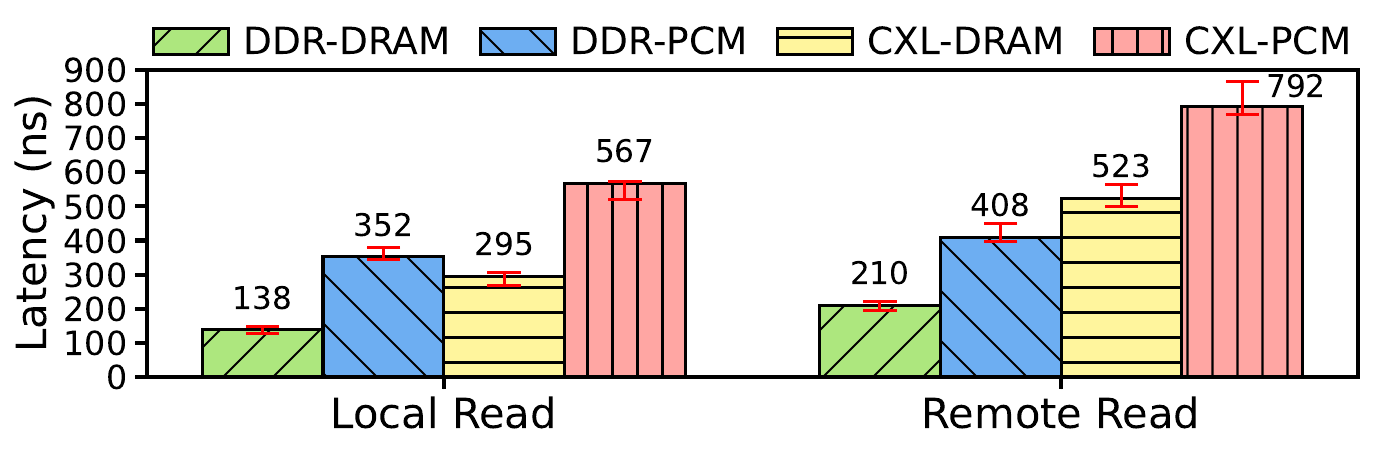}
\vspace{-10pt}
\caption{Median idle read latency under single-thread pointer chasing. Error bars show the 25th/75th percentiles.}
\vspace{-10pt}
\label{fig:read_latency}
\end{figure}

\begin{figure}[t]
\centering
\includegraphics[width=0.47\textwidth]{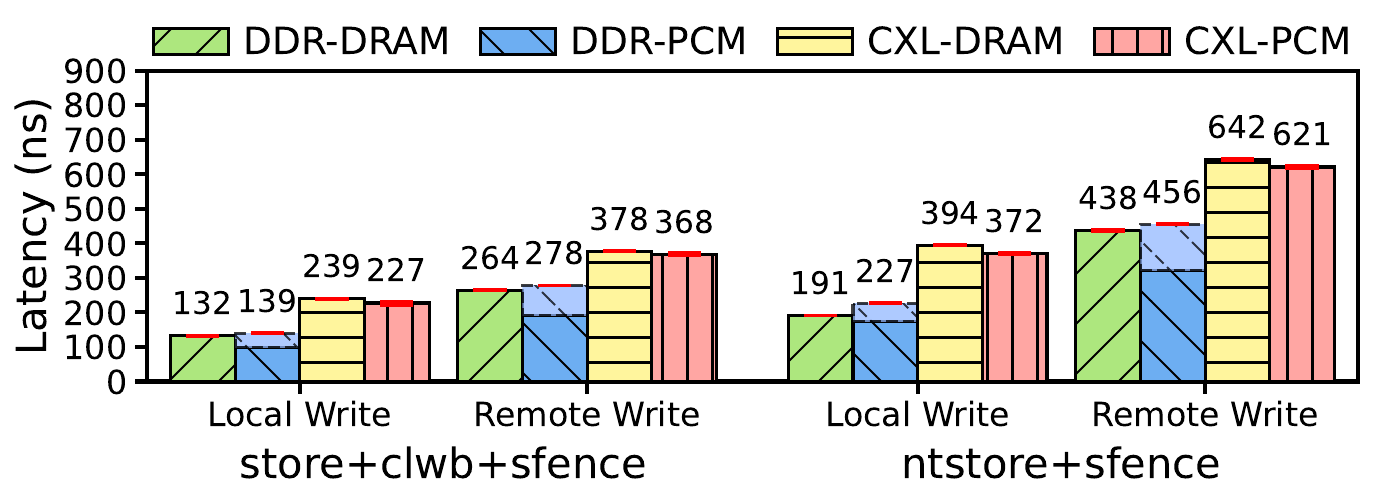}
\vspace{-10pt}
\caption{Median idle accepted-to-memory write latency with \texttt{ntstore} and \texttt{store+clwb}. Error bars show the 25th/75th percentiles.}
\label{fig:write_latency}
\vspace{-15pt}
\end{figure}

We used the pointer-chasing and write-latency kernels in PMBench to measure idle read and write latencies of four devices under local and remote (cross-UPI) accesses. For reads, the working set is at least 4$\times$ the LLC capacity to ensure all accesses reach the memory devices. For writes, the target cache line is first loaded into the cache; then we evaluate \texttt{ntstore} and \texttt{store+clwb}, each followed by an \texttt{sfence}. We measure accepted-to-memory write latency as defined in Fig.~\ref{fig:optane_CXL}c, without requiring media programming to complete. Fig.~\ref{fig:read_latency} and~\ref{fig:write_latency} show the median and interquartile range (IQR) of read and write latencies across 2K accesses.

\textbf{Read latency.} The local read latency of CXL-DRAM (\SI{295}{\nano\second}) is $\sim$\SI{157}{\nano\second} higher than DDR-DRAM (\SI{138}{\nano\second}). CXL-PCM (\SI{567}{\nano\second}) incurs an additional \SI{272}{\nano\second} over CXL-DRAM and is $\sim$\SI{215}{\nano\second} slower than DDR-PCM (\SI{352}{\nano\second}). These end-to-end latency differences combine interconnect, medium, and controller effects, with additional host-platform differences in comparisons involving DDR-PCM. Both PCM devices remain on the sub-\si{\micro\second} scale, well below SSD access latency (20--\SI{200}{\micro\second}).  
Remote reads across UPI links increase latency for all devices.
Interestingly, the latency increment and fluctuation for CXL-attached devices are substantially larger than those for DDR-attached devices, reaching roughly $3\times$. This is consistent with the fact that remote CXL accesses must traverse both UPI and the remote CXL hierarchy, compounding protocol-conversion and queuing overheads~\cite{exploring_cxl,Systematic_scale}.

\textbf{Accepted-to-memory write latency.} We measure the latency for data to be accepted by the memory subsystem, where it may remain buffered pending backend media programming. Because DDR-PCM resides on a different host platform (Optane server) from the other three devices (SPR-CXL server), we normalize and adjust the raw DDR-PCM measurements by adding the DDR-DRAM latency gap between the two servers. These adjusted values are shown as semi-transparent bars in Fig.~\ref{fig:write_latency}. Since writes do not access the backend medium immediately, the accepted-to-memory write latencies of all four devices cluster by memory interconnect: DDR-attached devices and CXL-attached devices form two distinct groups. The CXL-attached devices exhibit approximately \SI{100}{\nano\second} higher host-observed write latency for local access and \SI{200}{\nano\second} for remote access than the DDR-attached devices; these differences include host and device effects as well as interconnect overhead.
Across all devices, \texttt{ntstore} consistently incurs a higher latency than \texttt{store+clwb}. This is because \texttt{store+clwb} initially hits the CPU cache and only flushes the line afterward, allowing the cache hierarchy to absorb part of the write latency.

\finding{2}{\textbf{(a)} CXL-PCM retains sub-\si{\micro\second} read latency despite higher access costs than both DDR-PCM and CXL-DRAM. 
\textbf{(b)} Accepted-to-memory write latency clusters by interconnect (DDR vs. CXL) rather than by medium (DRAM vs.\ PCM).
\textbf{(c)} Cross-UPI accesses impose a $3\times$ larger latency increment on CXL-attached than DDR-attached devices, due to the longer multi-protocol path.}

\begin{figure}[t]
\centering
\includegraphics[width=0.44\textwidth]{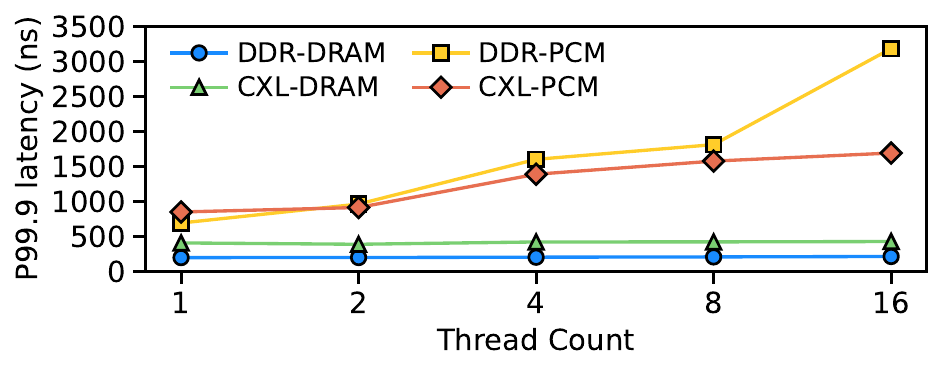}
\caption{P99.9 read latency of four memory devices versus pointer-chasing thread count.}
\label{fig:tail_latency}
\vspace{-10pt}
\end{figure}

\subsubsection{Tail Latency}
\label{sec:tail_latency}

To evaluate latency stability under concurrency, we ran 1 to 16 concurrent pointer-chasing threads and recorded P99.9 latency for each memory device. 
Fig.~\ref{fig:tail_latency} shows modest increases in P99.9 read latency from 201 to \SI{220}{\nano\second} for DDR-DRAM and from 387 to \SI{432}{\nano\second} for CXL-DRAM as the thread count scales from 1 to 16. The modest DDR-DRAM increase is consistent with low bandwidth pressure: 16 pointer-chasing threads generate only \SI{6.62}{\giga\byte\per\second} (21\% of its measured peak read bandwidth). 
In contrast, both PCM-based devices exhibit higher P99.9 latencies, reflecting longer media access times. Notably, with a single thread, CXL-PCM already shows higher tail latency than DDR-PCM, consistent with the additional latency of the CXL access path. However, as the thread count increases, CXL-PCM exhibits less tail-latency amplification, and its absolute P99.9 latency remains well below that of DDR-PCM at high thread counts, indicating lower sensitivity to concurrent accesses in this workload. One contributing factor may be the difference in memory controller architecture. DDR-PCM shares the host-side iMC with DDR-DRAM, introducing potential trade-offs in queuing and scheduling to accommodate both memory types \cite{optane_empirical,optane_chara,optane_imc}, whereas CXL-PCM bypasses the iMC and uses a dedicated device-side controller, affording greater scope for PCM-specific optimizations \cite{HeteroMem,understandCXL,smart_cxl}. This concurrency advantage of CXL-PCM is further reflected in the bandwidth evaluation in \S\ref{sec:mt_bandwidth}.

\finding{3}{Both CXL-PCM and DDR-PCM exhibit heavy-tailed read latency; under high concurrency, CXL-PCM shows lower tail-latency amplification than DDR-PCM.}

\subsection{Bandwidth}
\label{sec:bandwidth}
\subsubsection{Multi-thread Bandwidth}
\label{sec:mt_bandwidth}

We used the traffic generator in PMBench to measure the bandwidth of four memory devices at thread counts from 1 to 16. Sequential access covers four operation types: \texttt{load}, \texttt{ntstore}, \texttt{store+clwb}, and \texttt{store}. The two DRAM-based devices used a \SI{64}{\byte} access granularity, while DDR-PCM and CXL-PCM used their respective optimal granularities of \SI{256}{\byte} and \SI{128}{\byte}. Random access measurements focus on the two PCM devices and use a uniform \SI{64}{\byte} granularity. These bandwidth measurements characterize single-device performance under the interface configurations listed in Table~\ref{table:system_configs}. Bandwidth scaling across multi-channel or multi-device depends on the system's interleaving configuration.

\begin{figure}[t]
\centering
\includegraphics[width=0.49\textwidth]{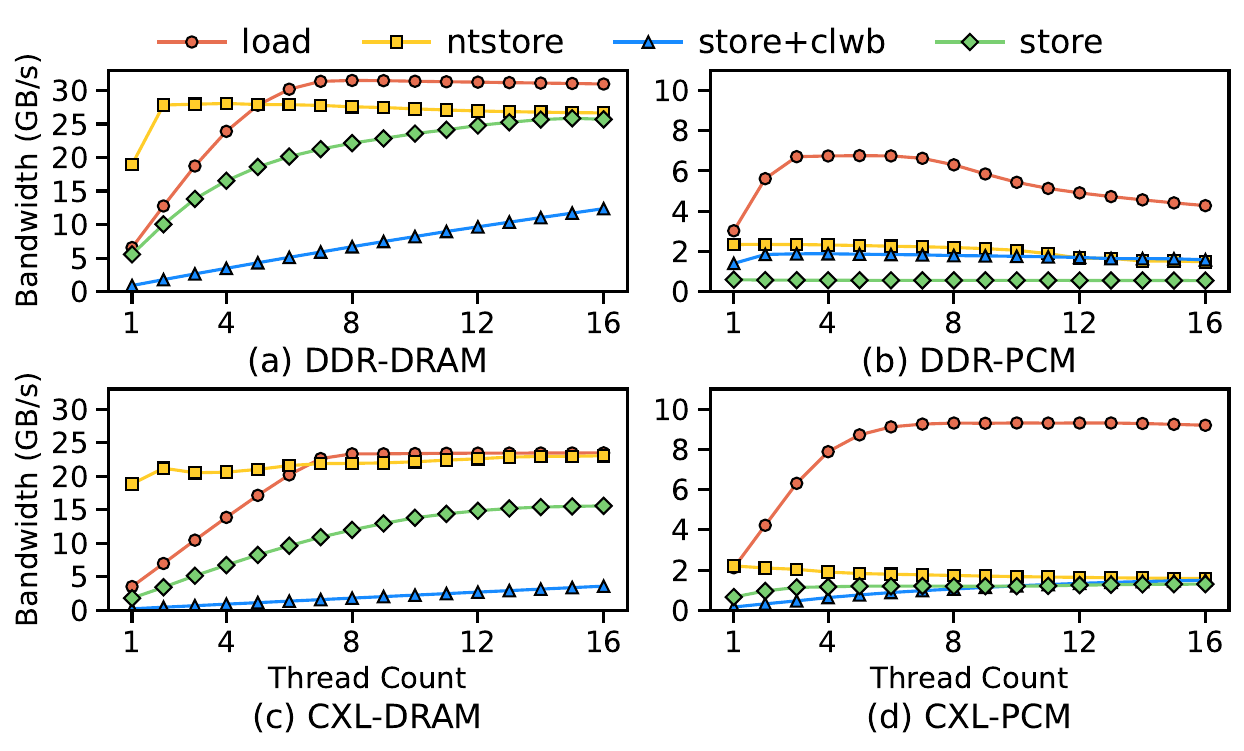}
\caption{Sequential bandwidth of four memory devices versus thread count.
}
\label{fig:seq_bw}
\vspace{-10pt}
\end{figure}

\begin{figure}[t]
\centering
\includegraphics[width=0.46\textwidth]{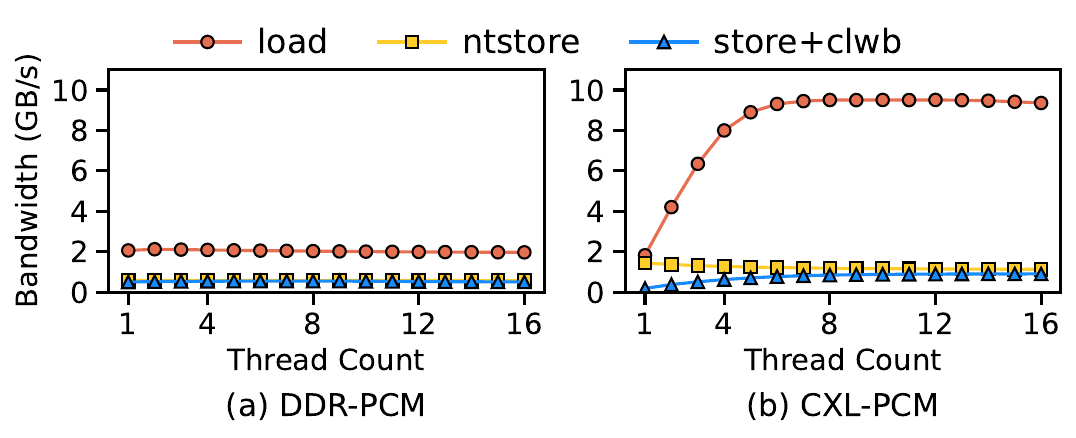}
\caption{Random \SI{64}{\byte} access bandwidth for DDR-PCM and CXL-PCM at varying thread count.}
\label{fig:rand_bw}
\end{figure}

\textbf{Sequential access bandwidth.} As shown in Fig.~\ref{fig:seq_bw}a\&c, DDR-DRAM and CXL-DRAM bandwidth scale almost linearly with thread count until saturation, with relatively symmetric read (load) and write (ntstore) bandwidths. In contrast, Fig.~\ref{fig:seq_bw}b\&d show DDR-PCM and CXL-PCM saturate much earlier, particularly for \texttt{ntstore}, which reaches its peak with a single thread. These PCM devices exhibit substantial read/write asymmetry, with read bandwidth approximately 3--4$\times$ write bandwidth. CXL-PCM achieves higher peak read bandwidth and comparable write bandwidth compared to DDR-PCM (\SI{9.3}{\giga\byte\per\second} vs. \SI{6.8}{\giga\byte\per\second} for \texttt{load}; \SI{2.2}{\giga\byte\per\second} vs. \SI{2.3}{\giga\byte\per\second} for \texttt{ntstore}). The \texttt{load} curve for DDR-PCM follows an increase-then-decrease pattern, a known effect caused by the interaction between internal DDR-PCM queuing and the host iMC~\cite{optane_empirical}. CXL-PCM instead displays an increase-then-plateau pattern, maintaining stable bandwidth after saturation. This contrast suggests that the device-side CXL controller, which operates independently of DDR timing constraints, may help sustain bandwidth under high concurrency.
Regarding the \texttt{ntstore} curves, both PCM devices show a slight decline, as hybrid write traffic from different threads converges on the PCM device, thus disrupting write coalescing and increasing internal write amplification~\cite{intel_opt_manual}.
On DDR-PCM, the measured bandwidth of \texttt{store} is smaller than that of \texttt{store+clwb}. This is because \texttt{store} depends on cache eviction, which randomizes the write stream, whereas \texttt{store+clwb} proactively flushes cachelines and preserves sequential ordering more effectively. On CXL-PCM, the two curves are very close, indicating a low sensitivity to the access pattern. This behavior may arise in part from the internal scheduling of the controller and the reduced write amplification associated with the \SI{128}{\byte} access granularity of CXL-PCM.

\textbf{Random access bandwidth.} Fig.~\ref{fig:rand_bw}a shows that DDR-PCM suffers a $3.3\times$ reduction in read bandwidth and a $4\times$ reduction in write (ntstore) bandwidth under random access compared to the results of sequential access in Fig.~\ref{fig:seq_bw}b. Comparing Fig.~\ref{fig:rand_bw}b and Fig.~\ref{fig:seq_bw}d reveals that CXL-PCM maintains a balanced random and sequential read bandwidth while its random write bandwidth is slightly smaller than the sequential bandwidth due to the internal write amplification effect. 

\finding{4}{\textbf{(a)} CXL-PCM exhibits significant read/write asymmetry inherent to the PCM medium. \textbf{(b)} CXL-PCM achieves higher peak read bandwidth and comparable write bandwidth relative to DDR-PCM, with stable read bandwidth at high concurrency. \textbf{(c)} CXL-PCM is largely insensitive to access pattern (sequential vs. random), whereas DDR-PCM loses $3$--$4\times$ bandwidth under random access.}

\begin{figure}[t]
\centering
\includegraphics[width=0.47\textwidth]{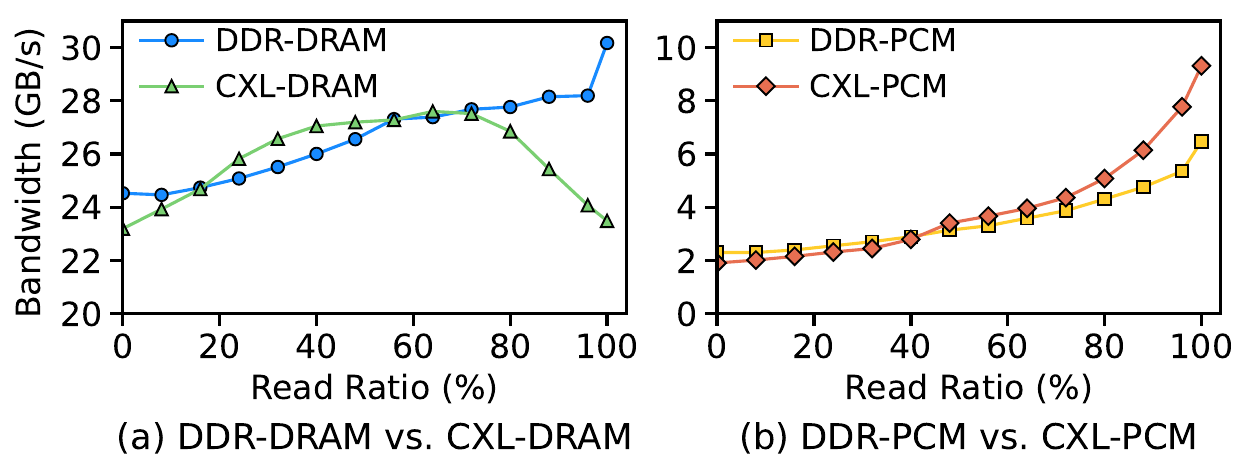}
\caption{Sequential bandwidth of four memory devices at varying read ratios.}
\label{fig:rw_mix}
\end{figure}

\subsubsection{Read-Write Mix Bandwidth}
\label{sec:rw_mix}

To understand how read/write ratio affects memory bandwidth, we varied the \texttt{load}-to-\texttt{ntstore} ratio and measured the total bandwidth using 8 threads on four devices. As shown in Fig.~\ref{fig:rw_mix}a, the two DRAM-based devices exhibit  interconnect-dominant behavior. The DDR-DRAM bandwidth rises as the read ratio increases, because the half-duplex DDR bus handles reads more efficiently than writes under contention. CXL-DRAM, which benefits from the full-duplex CXL link, achieves a mixed read/write bandwidth higher than either its pure read or pure write bandwidth. For the two PCM-based devices shown in Fig.~\ref{fig:rw_mix}b, the bandwidth is instead dominated by the read/write asymmetry of the PCM medium. The bandwidth increases monotonically with the read ratio and reaches its maximum at pure read traffic. The full-duplex advantage of the CXL link is masked by the large performance gap between read and write of PCM medium.

\finding{5}{Under mixed read/write traffic, CXL-PCM bandwidth is dominated by the read/write asymmetry of the PCM medium. The bandwidth gain from the full-duplex CXL link is only visible on CXL-DRAM where the backend DRAM exhibits read/write symmetric.}

\begin{figure}[t]
\centering
\includegraphics[width=0.46\textwidth]{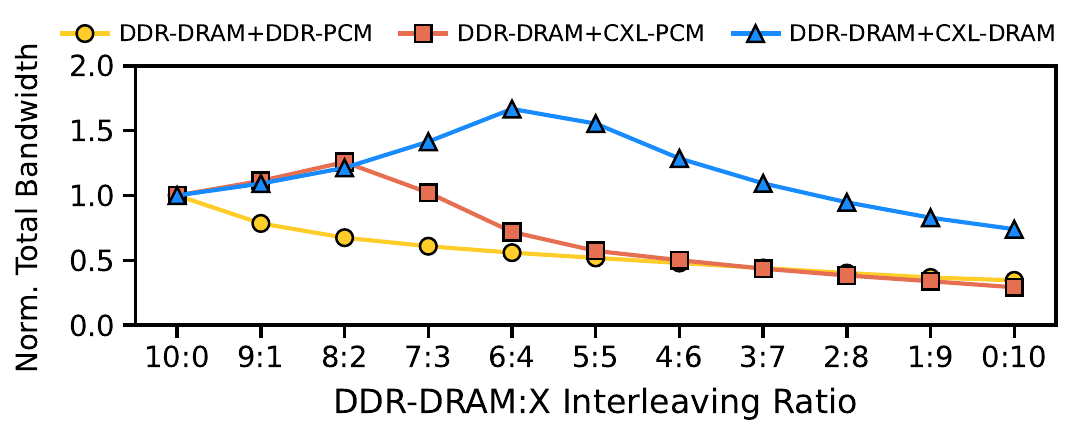}
\caption{Aggregate bandwidth when interleaving DDR-DRAM with each of DDR-PCM, CXL-PCM, and CXL-DRAM at varying weights.}
\label{fig:agg_bw}
\end{figure}

\subsubsection{Aggregate Bandwidth}
\label{sec:agg_bw}

A key advantage of CXL memory expanders is their ability to expand both the system memory capacity and bandwidth simultaneously. To quantify this benefit, we performed weighted interleaving by distributing pages across DDR-DRAM and each expansion device at interleaving ratios of 10:0 to 0:10 and measured the aggregate system read bandwidth using 16 threads. Each curve is normalized to its respective DDR-DRAM-only (10:0) baseline.

As shown in Fig.~\ref{fig:agg_bw}, the bandwidth of DDR-DRAM + DDR-PCM decreases monotonically as the proportion of DDR-PCM increases, providing no bandwidth expansion at all. DDR-PCM adds capacity using existing DDR channel resources, without introducing an additional bandwidth path.
Moreover, prior work has shown that mixing these two memory types leads to contention at the iMC, causing noisy-neighbor effects that reduce total system bandwidth \cite{noisy_bandwidth1,noisy_bandwidth2}. In contrast, interleaving DDR-DRAM with either CXL device yields clear bandwidth expansion benefits because the DDR and CXL links operate independently. The combinations of DDR-DRAM + CXL-DRAM and DDR-DRAM + CXL-PCM attain peak aggregate bandwidth gains of 1.67$\times$ and 1.26$\times$ at ratios of 6:4 and 8:2, respectively. However, the bandwidth-expansion window for CXL-PCM is very narrow; as its proportion increases beyond the optimal ratio, system bandwidth drops quickly because the slower PCM backend becomes the bottleneck.

\finding{6}{CXL-attached memory expands both system capacity and bandwidth through an independent CXL link. The achieved gain depends on the expansion device's bandwidth and the data placement ratio.}

\subsection{Persist Barrier Overhead}
\label{sec:persistency_overhead}

The preceding subsections characterize load/store behavior without persistence requirements. Persistent software additionally issues flush and fence instructions, whose cost depends on the path from the CPU to the persistence domain. Since CXL relocates this path from the DDR bus to the CXL link, we quantify the resulting persist-barrier cost on both PCM devices. We used persistence-oriented write microkernels in PMBench to measure the per-object execution cost of four representative write combinations. Each kernel writes \SI{256}{\byte} objects sequentially to a \SI{512}{\mega\byte} working set, which exceeds 4$\times$ the LLC capacity on both platforms to minimize cache effects. \texttt{nt+sfence} employs the \texttt{ntstore} instruction and issues one \texttt{sfence} per object. \texttt{st+clwb} uses ordinary \texttt{store} instructions. The \textit{serial} suffix denotes a \texttt{clwb} and \texttt{sfence} after every store, whereas the \textit{batch} suffix denotes a batch of \texttt{clwb} instructions followed by a single \texttt{sfence} after all stores for one object complete. Both \texttt{ntstore+sfence} and \texttt{store+clwb+sfence} guarantee persistence on the evaluated platforms. In contrast, \texttt{st+sfence} omits explicit cache writeback and serves as a performance-only baseline on ADR-based DDR-PCM platform, but guarantees persistence on our CXL-PCM platform, where GPF protection encompasses CPU caches.
Together, these four combinations span from the most conservative to the most aggressive persistence write strategy.

\begin{figure}[t]
\centering
\includegraphics[width=0.45\textwidth]{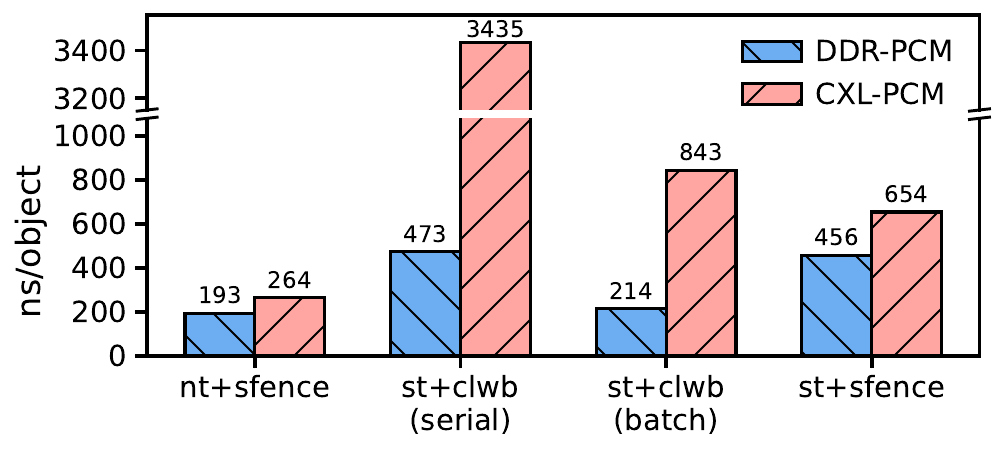}
\caption{Per-object persistence write cost on DDR-PCM and CXL-PCM.}
\label{fig:persist_overhead}
\end{figure}

As shown in Fig.~\ref{fig:persist_overhead}, \texttt{nt+sfence} exhibits the lowest overhead on both platforms. \texttt{st+clwb} (serial), representing dense per-line flushing, incurs the highest overhead, most severely on CXL-PCM, where it is 7.2$\times$ slower than on DDR-PCM, as each flush traverses the CXL link and strict per-store serialization amplifies this cost. Switching to batched flushing (\texttt{st+clwb} (batch)) substantially reduces this penalty. The effect of \texttt{clwb} differs qualitatively between the two platforms. On DDR-PCM, omitting explicit flushes (\texttt{st+sfence}) leads to higher write cost, because cache eviction randomizes the write stream and disrupts write coalescing, consistent with the observation in \S\ref{sec:mt_bandwidth}. In contrast, \texttt{st+clwb} (batch) achieves performance comparable to \texttt{ntstore} by preserving sequential ordering. On CXL-PCM, this trend is reversed: omitting \texttt{clwb} improves performance by eliminating costly cross-link flush transactions, and CXL-PCM is insensitive to random access, as discussed in \S\ref{sec:mt_bandwidth}.

\begin{figure}[t]
\centering
\includegraphics[width=0.40\textwidth]{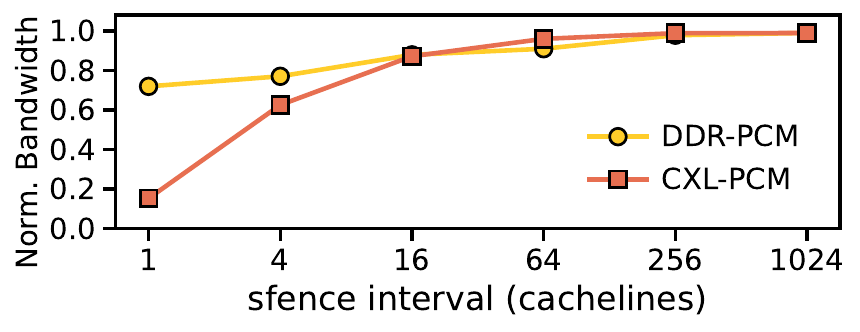}
\caption{Write bandwidth versus varying \texttt{sfence} interval, normalized to the no-\texttt{sfence} baseline.}
\label{fig:sfence_overhead}
\end{figure}

We further quantified the serialization cost of \texttt{sfence} by sweeping its insertion interval from every cacheline to every 1024 cachelines. As shown in Fig.~\ref{fig:sfence_overhead}, frequent \texttt{sfence} operations exert only a modest impact on DDR-PCM bandwidth. In contrast, the overhead on CXL-PCM increases non-linearly with insertion frequency: issuing one \texttt{sfence} per cacheline reduces bandwidth to prohibitive $0.15\times$ of the peak value. CXL-PCM bandwidth recovers quickly once the interval exceeds 16 cachelines, suggesting that batching \texttt{sfence} at 16 cachelines or coarser suffices to avoid the serialization cliff.

\finding{7}{\textbf{(a)} The \texttt{ntstore} achieves optimal persistence performance on both DDR-PCM and CXL-PCM. \textbf{(b)} Per-cacheline flushing and fencing incur substantially higher overhead on CXL-PCM platform than on DDR-PCM. 
\textbf{(c)} The performance role of \texttt{clwb} reverses between the two platforms: omitting explicit flushes improves CXL-PCM performance but degrades DDR-PCM performance; this holds only when the persistence domain covers CPU caches and ordering barriers remain in place.}

\section{Real-World Application Evaluation}
\label{sec:app_eval}

This section evaluates at the application level whether persistent applications designed for DDR-PCM can migrate to CXL-PCM, and the value of CXL-PCM as a memory expansion tier for HPC, cloud, and AI applications.

\begin{figure}[t]
\centering
\includegraphics[width=0.37\textwidth]{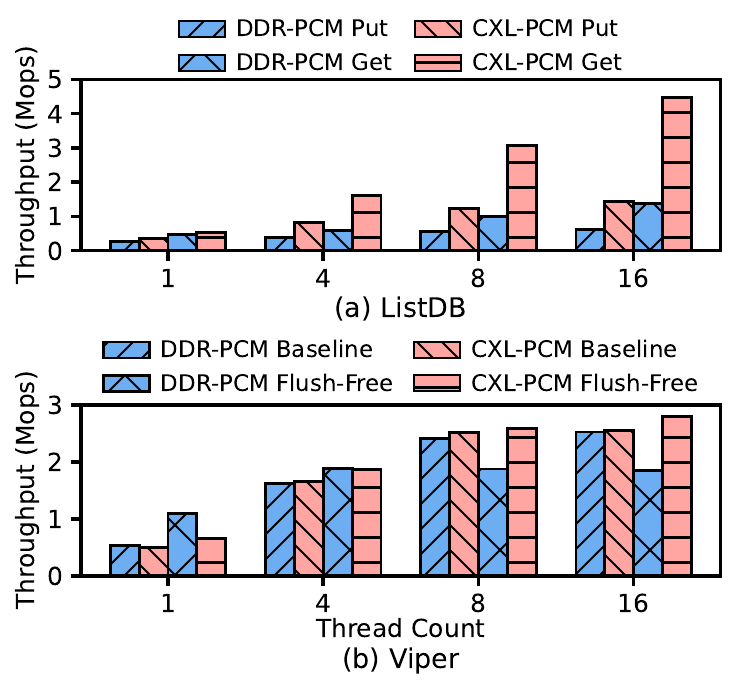}
\caption{Throughput of ListDB and Viper on DDR-PCM and CXL-PCM under varying thread count. DDR-PCM Flush-Free does not guarantee persistence.}
\label{fig:persistent_apps}
\end{figure}

\subsection{CXL-PCM for Persistent Applications}
\label{sec:persistent_apps}

To examine the feasibility of migrating existing persistent software from DDR-PCM to CXL-PCM, we evaluated two persistent key-value stores originally designed for DDR-PCM. ListDB~\cite{listdb} converts updates into append-style writes and reorganizes the skip-list structure to reduce small random writes and write amplification. Viper~\cite{viper} maintains its index in DRAM and stores values on persistent memory, optimizing multi-threaded concurrency and write layout to prioritize sequential and aligned writes.

\textbf{ListDB.} We ran unmodified ListDB on DDR-PCM and CXL-PCM, measuring the throughput of random \texttt{Put} and \texttt{Get} operations on 5~million $\langle$\SI{16}{\byte}, \SI{200}{\byte}$\rangle$ key-value pairs under varying thread count. As shown in Fig.~\ref{fig:persistent_apps}a, CXL-PCM outperforms DDR-PCM across all thread counts, and the performance gap widens as concurrency increases. At 16 threads, CXL-PCM achieves up to $3.24\times$ the throughput of DDR-PCM. These results indicate that DDR-PCM-oriented optimizations, such as coarse-grained \SI{200}{\byte} writes and sequential appends, remain effective on CXL-PCM. CXL-PCM further benefits from its higher read bandwidth and more stable multi-thread scalability, as established in \S\ref{sec:mt_bandwidth}.

\textbf{Viper.} We evaluated unmodified Viper as the baseline and a \emph{Flush-Free} variant that removes explicit cache flushes from the write path while retaining one \texttt{sfence} per put. Flush-Free preserves persistence on CXL-PCM platform, whose persistence domain includes CPU caches, but serves only as a performance baseline on ADR-based DDR-PCM.
We measured throughput of sequentially inserting 20~million $\langle$\SI{16}{\byte}, \SI{200}{\byte}$\rangle$ key-value pairs under varying thread counts. As shown in Fig.~\ref{fig:persistent_apps}b, DDR-PCM slightly outperforms CXL-PCM at a single thread due to its lower per-flush overhead, whereas CXL-PCM outperforms DDR-PCM with multiple threads. The Flush-Free configuration yields opposite results on the two platforms. On DDR-PCM, removing flush instructions degrades throughput at high concurrency ($0.73\times$ the baseline at 16 threads) because cache eviction randomizes the write stream, consistent with \S\ref{sec:mt_bandwidth} and \S\ref{sec:persistency_overhead}. On CXL-PCM, removing flush instructions improves throughput by eliminating costly cross-link flush transactions ($1.10\times$ the baseline at 16 threads), confirming the persistence overhead analysis in \S\ref{sec:persistency_overhead}. This contrast confirms Finding~7c at the application level: the performance role of \texttt{clwb} reverses between DDR-PCM and CXL-PCM.

\takeaway{1}{\textbf{(a)} Persistent key-value stores designed for DDR-PCM operate on CXL-PCM without modification and achieve comparable or higher throughput; coarse-grained aligned writes and sequential append optimizations remain effective. \textbf{(b)} CXL-PCM bandwidth advantage over DDR-PCM widens at high concurrency, benefiting from higher read bandwidth and more stable multi-thread scalability.}

\begin{figure}[t]
\centering
\includegraphics[width=0.5\textwidth]{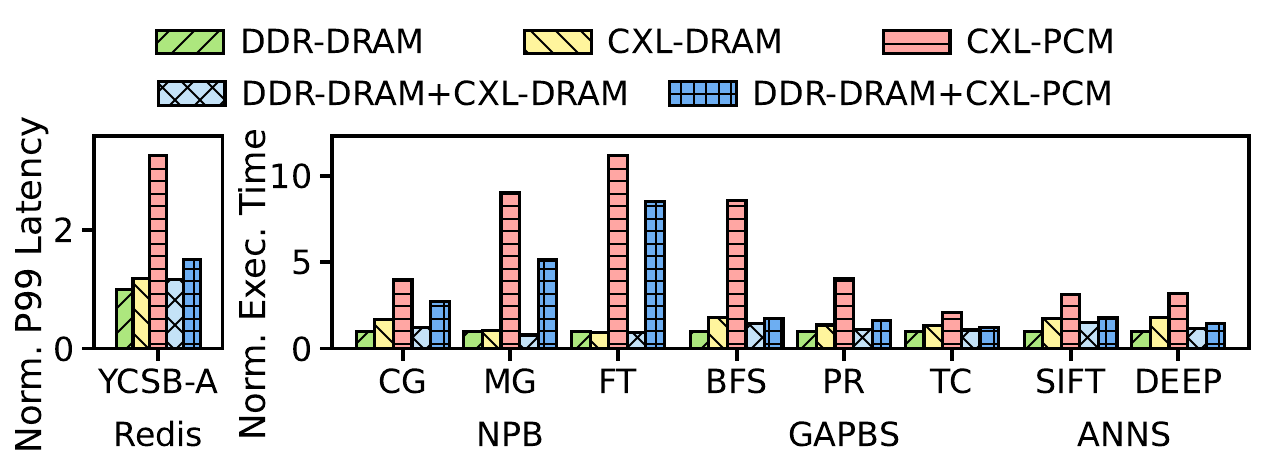}
\caption{Application performance under single-tier and TPP-managed tiered-memory placement, normalized to DDR-DRAM. Lower is better.}
\label{fig:volatile_apps}
\end{figure}

\subsection{CXL-PCM for HPC and Cloud Applications}
\label{sec:volatile_apps}
This section evaluated CXL-PCM as a volatile expansion memory tier on eight conventional HPC and cloud applications, and examined whether a tiered memory management policy designed for CXL-DRAM, such as TPP~\cite{tpp}, remains effective on the slower and read-write asymmetric CXL-PCM. Fig.~\ref{fig:volatile_apps} compares five configurations: three single memory tiers, namely DDR-DRAM, CXL-DRAM, and CXL-PCM, and two TPP-managed tiered configurations that combine DDR-DRAM with CXL-DRAM and with CXL-PCM, respectively. For the tiered configurations, we pinned pages with \texttt{mlock} \cite{mlock} to leave \SI{4}{\giga\byte} available to the application under test, whose resident-set sizes (RSS) span 8--\SI{39}{\giga\byte}. Redis~\cite{redis} served YCSB-A workload~\cite{ycsb} over 5.5~million records at 45K QPS and reported P99 latency; NPB~\cite{npb} used Class~D and GAPBS~\cite{gapbs} used Scale~25. ANNS used the CPU-based IVF-PQ implementation in Faiss~\cite{faiss} on SIFT100M~\cite{sift} and DEEP100M~\cite{deep}, issuing 10000 queries and achieving recall@10 of 0.93. All experiments used 16 threads.

As a single memory tier, CXL-PCM degrades performance by 5.39$\times$ on average, retaining only 18.6\% of DDR-DRAM performance, while CXL-DRAM stays within 1.44$\times$. This indicates that serving an entire working set from the slower CXL-PCM is not a viable deployment mode. In contrast, TPP improves CXL-PCM by 1.32--4.86$\times$ without any modification, reaching up to 82.2\% of DDR-DRAM performance, which shows that a CXL-DRAM-oriented tiering policy remains effective on CXL-PCM. Table~\ref{tab:tpp_placement} reports each workload's steady-state RSS and the corresponding fraction of pages resident in the CXL tier. These performance gains are achieved while 59.94--93.68\% of application pages remain resident in CXL-PCM. However, the benefit depends on where the application bottleneck lies. Memory latency-sensitive applications, such as Redis and BFS, gain the most, since promoting hot pages to DDR-DRAM substantially reduces their access latency. Memory bandwidth-sensitive applications, such as MG and FT, gain far less, because they access a large number of pages in parallel and the pages remaining on CXL-PCM throttle overall performance. We further observed that MG and FT issue read and write traffic at a ratio close to 1:1, which allows the read-write symmetric CXL-DRAM to obtain the full-duplex gain of the CXL link (\textit{Finding 5}) and match DDR-DRAM performance, whereas CXL-PCM cannot. Closing this gap calls for a read/write hotness-aware tiering policy tailored to PCM, which we leave to future work. Beyond performance, CXL-PCM's significantly lower per-GB cost translates into favorable cost efficiency for these memory-intensive applications, as quantified in \S\ref{sec:cost_model}.

\begin{table}[t]
  \centering
  \caption{CXL-resident page fractions under tiered configurations.}
  \label{tab:tpp_placement}
  \small
  \setlength{\tabcolsep}{6pt}
  \begin{tabular}{lccc}
    \toprule
    Workload & RSS (GiB) & CXL-DRAM (\%) & CXL-PCM (\%) \\
    \midrule
    Redis & 11.45 & 82.20 & 73.63 \\
    CG    & 16.26 & 80.19 & 81.04 \\
    MG    & 26.44 & 87.09 & 87.14 \\
    FT    &  9.99 & 74.82 & 75.31 \\
    BFS   &  8.63 & 62.91 & 59.94 \\
    PR    &  8.84 & 60.89 & 60.07 \\
    TC    &  8.33 & 59.44 & 62.83 \\
    SIFT  & 15.85 & 82.59 & 84.28 \\
    DEEP  & 38.93 & 92.88 & 93.68 \\
    \bottomrule
  \end{tabular}
\end{table}

\takeaway{2}{CXL-PCM is unsuitable as the sole memory tier for a complete application working set, retaining only 18.6\% of DDR-DRAM performance on average. Existing memory tiering policies (e.g., TPP) can greatly compensate for this loss, reaching up to 82.2\% of DDR-DRAM \mbox{performance}.}

\begin{figure}[t]
\centering
\includegraphics[width=0.48\textwidth]{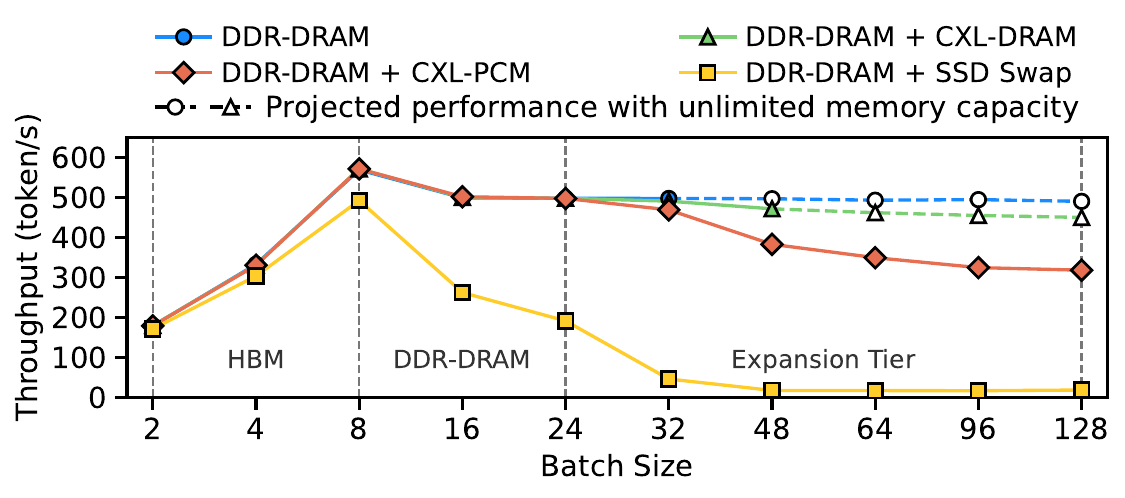}
\caption{Active KV cache concurrency supported by different memory expansion strategies under a fixed procurement budget.}
\label{fig:llm_capacity}
\end{figure}

\subsection{CXL-PCM for LLM Inference}
\label{sec:llm}

Efficient  LLM inference relies on the KV cache mechanism, whose size grows linearly with active sequence length and count. As KV cache can quickly exceed GPU HBM capacity~\cite{LLMkvcache1,flexgen}, host-side offloading is commonly used to avoid KV recomputation~\cite{infinigen,mooncake,AdaptiveKV,flexgen}. CXL-PCM is well-suited for this role: (1) it offers byte-addressable capacity that scales well beyond local DRAM at a small fraction of its cost; (2) the decode phase repeatedly reads prior cached blocks while writes are append-only, a read-dominant pattern that maps naturally onto CXL-PCM's asymmetric read/write performance and reduces PCM write wear to extend device lifetime; and (3) its non-volatility enables persistent prefix caches that survive power loss and support fast inference recovery after reboot. We evaluated CXL-PCM in two roles: as a cost-efficient active context tier that extends the set of concurrently retained KV cache beyond GPU HBM~\cite{vllmPaper,fastserve}, and as a persistent prefix cache store that eliminates repeated prefill for long-lived per-user or shared prefix cache after a system reboot~\cite{prefix1,mooncake}. Both experiments ran Llama-3.1-8B (BF16) \cite{llama8B} on a single H100 using vLLM~\cite{vllmcode}. We enabled six memory channels on the H100 socket to shift the bandwidth bottleneck to PCIe, reflecting realistic deployment conditions. The SSD baseline uses two Intel D3-S4520 enterprise SATA SSDs, as specified in Table~\ref{table:system_configs}. 

\begin{table}[t]
  \centering
  \caption{Per-tier KV-transfer bandwidth utilization at batch size 128.}
  \label{tab:kv_bandwidth}
  \small
  \setlength{\tabcolsep}{4pt}
  \begin{tabular}{lcccc}
    \toprule
    & \multicolumn{2}{c}{DDR-DRAM (\%)}
    & \multicolumn{2}{c}{CXL tier (\%)} \\
    \cmidrule(lr){2-3}\cmidrule(lr){4-5}
    Configuration & Read & Write & Read & Write \\
    \midrule
    DDR-DRAM           & 27.9 & 25.2 & ---  & ---  \\
    DDR-DRAM+CXL-DRAM & 28.0 & N/A & 95.5 & 51.9 \\
    DDR-DRAM+CXL-PCM  & 28.0 & N/A & 96.4 & 57.8 \\
    \bottomrule
  \end{tabular}
  \vskip 5pt
  \parbox{\columnwidth}{\footnotesize
  Read/write bandwidth is measured during each tier's KV transfers to/from the GPU during decode. \\ N/A: DDR-DRAM is fully occupied by prefill KV caches; decode-phase KV is written directly to the CXL tier. Read/write reference bandwidths (GB/s): DDR-DRAM 179.2/148.7; CXL-DRAM 23.5/23.1; CXL-PCM 9.3/2.3.}
\end{table}

\textbf{Active context offloading.} With 1024-token inputs and 128-token outputs, we used vLLM with \texttt{mlock} \cite{mlock} to cap the GPU and local DDR-DRAM KV pools at 8 and 24 concurrent requests, respectively, spilling larger batches into the expansion tier. We swept the batch size from 2 to 128 under the same round-robin policy and compared four memory expansion solutions at the same budget: DDR-DRAM,  CXL-DRAM, CXL-PCM, and SSD swap. As shown in Fig.~\ref{fig:llm_capacity}, up to a batch size of 24 all configurations remain fully local and throughput nearly coincides; SSD already underperforms at this point due to its reliance on pageable memory. Beyond that point, the four expansion strategies  start to diverge significantly. At batch size 128, CXL-DRAM and CXL-PCM retain 91\% and 66\% of the unlimited DDR-DRAM baseline, while SSD falls to just 4\%. 
Table~\ref{tab:kv_bandwidth} reports read/write bandwidth utilization during the decode phase at batch size 128, measured with Intel PCM over per-tier H2D/D2H KV-transfer windows and normalized to measured directional references; writes include only incremental KV writeback, excluding prefill. CXL-PCM reaches 96.4\%/57.8\% of its read/write references, indicating limited read-bandwidth headroom, while DDR-DRAM reads approach the GPU PCIe transfer limit at 50~GB/s (28.0\% of reference).
Under a fixed procurement budget, DRAM configurations can only afford limited capacity and cannot accommodate larger active context sets (solid markers indicate the reachable endpoint; hollow markers are beyond budget), whereas CXL-PCM extends to the largest tested batch. SSD offers ample capacity, but its throughput collapses at large batch sizes, rendering it unsuitable as an active KV cache tier. A detailed cost analysis is presented in \S\ref{sec:cost_model}.

\begin{figure}[t]
\centering
\includegraphics[width=0.48\textwidth]{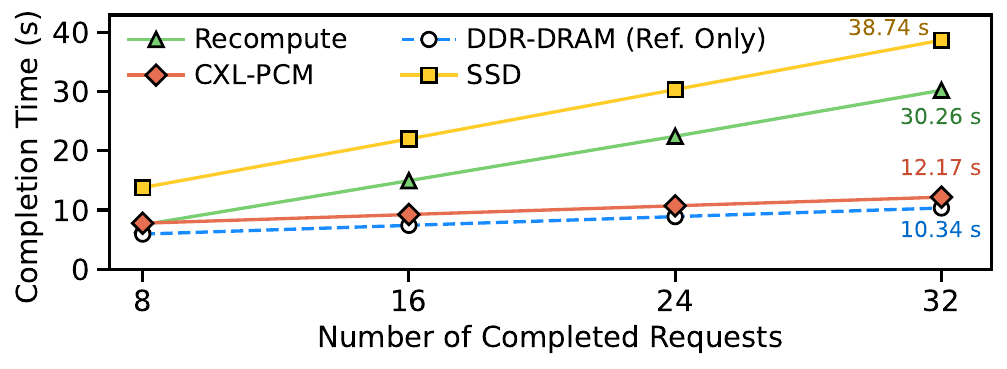}
\caption{Cumulative post-reboot request completion time for persistent prefix KV cache reload across memory tiers and GPU recomputation.}
\label{fig:prefix_recovery}
\end{figure}

\textbf{Persistent prefix cache offloading.} We first measured \textit{time-to-first-token} (TTFT) across different prefix lengths. At 1024 tokens, all reload paths are slower than recomputation. At 4096 and 8192 tokens, however, CXL-PCM reload achieves 1.2$\times$ and 1.9$\times$ speedups over recomputation, respectively, while SSD remains slower than recomputation at every tested length. We prefill the KV caches of 32 distinct 8192-token prefix requests, totaling \SI{32}{\giga\byte}, and persist them along with the metadata required for recovery. We then power-cycle the server and restart the inference service to evaluate recovery from the persisted prefix corpus. We measure the time from model-loading completion until all 32 requests finish, encompassing buffer allocation, metadata loading, KV file opening and mapping for reload paths, and subsequent KV reload or recomputation and request processing.
The GPU then processes these requests in batches of eight, with each request randomly generating between 8 and 32 output tokens. While the GPU decodes the current batch, the KV cache for the next batch is transferred in parallel, hiding part of the transfer latency through standard pipeline overlap. We compare three post-power-cycle recovery strategies: GPU recomputation, CXL-PCM reload, and SSD reload. DDR-DRAM reload is measured separately as an ideal reference, since its contents do not survive power loss.
As shown in Fig.~\ref{fig:prefix_recovery}, CXL-PCM completes all 32 requests in \SI{12.17}{\second}, achieving 2.49$\times$ and 3.18$\times$ speedups over GPU recomputation and SSD reload, respectively, while approaching the volatile DDR-DRAM baseline. Furthermore, the benefit of CXL-PCM is expected to grow as the prefix length increases and prefixes are shared across more requests.

\takeaway{3}{Under a fixed procurement budget, CXL-PCM's cost efficiency enables larger active KV context sets that DRAM cannot afford while maintaining acceptable throughput. As a persistent prefix store, CXL-PCM delivers 2.49$\times$ and 3.18$\times$ speedups over GPU recomputation and SSD reload respectively, making it a high-performance persistent tier for latency-sensitive LLM serving.}

\section{Cost-Performance Model}
\label{sec:cost_model}

The rising cost of high-capacity DRAM and limited DDR scalability make higher-density and lower-cost PCM attractive as an SCM tier. However, lower media cost alone does not guarantee system-level cost efficiency, which also depends on workload performance and deployment cost. Prior work proposed a useful abstract cost model for estimating the economic benefits of CXL memory expansion~\cite{exploring_cxl}. However, it focuses on CXL-DRAM under static data placement, leaving workload performance under real tiered-memory deployment and PCM-specific energy and endurance costs unmodeled. We therefore propose cost per effective GB ($C_{\mathrm{eff}}$), a workload-aware metric that jointly captures system cost and achieved performance, providing a unified basis for cost-efficiency comparison across heterogeneous memory and storage configurations.

Consider a memory expansion scenario where the existing local DRAM capacity is $M_{\mathrm{DDR}}$ and the target operating capacity is $M$. 
The expanded memory capacity $M-M_{\mathrm{DDR}}$ can be obtained using one of the following three memory device types: DDR-DRAM, CXL-DRAM, and CXL-PCM. 
Given device type $t$ and workload $w$, we define:
$$C_{\mathrm{eff}} = \frac{C_t(\hat{M}) + E_t}{M \cdot R_{t,w}},$$
where $C_t(\hat{M})$ is the procurement cost of the complete server configuration using $t$, $E_t$ is its operational energy cost over the service lifetime, $\hat{M}$ is the eventual procurement capacity after taking into account memory endurance, and $R_{t,w} \in (0,1]$ is the performance retention relative to all-DDR. A lower $C_{\mathrm{eff}}$ indicates higher cost efficiency.

\textbf{Procurement capacity $\hat{M}$}. DRAM has unlimited write endurance, thus $\hat{M}=M$. In contrast, CXL-PCM has finite write lifetime and may require additional capacity to amortize write wear. Let $D$ denote the nominal write budget per GB of usable capacity (i.e., the manufacturer's PBW rating divided by usable capacity), $B_w$ the average write bandwidth to the CXL-PCM tier for workload $w$ (measured via performance counter monitor~\cite{pcm}), $\lambda_w$ the write amplification factor (actual device writes divided by host-visible writes), and $T$ the target service lifetime. The provisioned capacity is the larger of the capacity requirement and the endurance requirement:
$$\hat{M} = \max\left(M,\frac{B_w \cdot \lambda_w \cdot T}{D}\right).$$
When the total write volume does not exceed the device endurance budget, $\hat{M} = M$ and cost is determined solely by media price and performance retention. Otherwise, additional capacity must be provisioned, with write wear amortized via device-internal wear leveling or multi-device distribution.

\textbf{Procurement cost $C_t(\hat{M})$}. This includes the server platform and the complete memory device with controller required to provision capacity $\hat{M}$. Based on public market data \cite{ddr_price1,ddr_price2,optane_price} and assumptions from prior work~\cite{exploring_cxl,optane_permabench,optane_price_paper}, we account for the additional controller cost of CXL devices and the lower cost of mass-produced PCM media relative to DRAM. The per-GB device costs therefore satisfy $p_{\mathit{CXL\text{-}PCM}} < p_{\mathit{DDR\text{-}DRAM}} < p_{\mathit{CXL\text{-}DRAM}}$.\footnote{DDR-DRAM: \$32/GB; CXL-DRAM: \$35/GB including a 10\% controller premium; CXL-PCM: \$5.4--\$15.3/GB based on DDR-PCM market prices.} For all-DDR expansion, $C_t(\hat{M})$ also accounts for the platform and high-density DIMM premiums required to reach the target capacity.

\textbf{Energy cost}. $E_t = e_t \cdot \hat{M} \cdot T$, where $e_t$ is the per-GB annual energy cost \cite{EIA,DRAMPower,MicronPower,optane2,PCMPower1}.\footnote{Electricity: \$0.14/kWh; DDR-DRAM power: $\sim$0.25 W/GB; CXL-PCM power: $\sim$0.04 W/GB. T = 5; PBW = 292.} DRAM incurs continuous refresh power; PCM eliminates refresh but has higher per-write energy. For a memory tier storing predominantly warm and cold data, CXL-PCM achieves lower average energy cost.

\begin{figure}[t]
\centering
\includegraphics[width=0.46\textwidth]{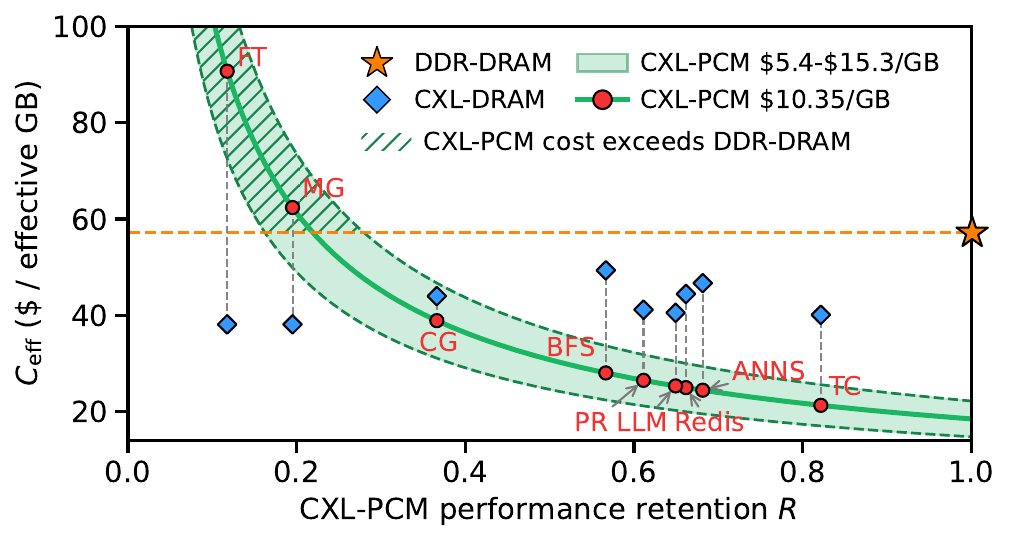}
\caption{Cost per effective GB ($C_{\mathrm{eff}}$) versus CXL-PCM performance retention normalized to DDR-DRAM.}
\label{fig:cost_model}
\end{figure}

\begin{table*}[t]
\centering
\caption{CXL-PCM characteristic categorization.}
\label{tab:characteristic_categorization}
\resizebox{1.0\textwidth}{!}{
\begin{tabular}{clllll}
\toprule
\textbf{Ref. Device} & \textbf{Characteristic}
& \textbf{Relevant Factors} & \textbf{Applicability}
& \textbf{Generalizability} & \textbf{Findings} \\
\midrule
\multirow{5}{*}{DDR-PCM}
& 1. Smaller internal access granularity
  (\SI{128}{\byte} vs. \SI{256}{\byte})
& Ctrl. design & This device & Specific & F1 \\

& 2. Seq. and rand. access insensitivity, high thread concurrency
& Ctrl. design & This device & Specific & F3, F4(b)(c) \\

& 3. Larger access latency, higher cross-NUMA penalty$^{*}$
& CXL architecture & CXL type-3 devices & Generalizable & F2 \\

& 4. Simultaneous capacity and bandwidth expansion$^{*}$
& CXL architecture & CXL type-3 devices & Generalizable & F6 \\

& 5. Higher persist-barrier overhead
& CXL architecture & CXL-PMem devices & Specific & F7 \\

\midrule
\multirow{4}{*}{CXL-DRAM}
& 6. Data persistence
& PCM medium
& CXL-PMem devices & Specific & F7 \\

& 7. R/W bandwidth asymmetry, full-duplex link gain is masked
& PCM medium & PCM-based devices & Generalizable & F4(a), F5 \\

& 8. Write amplification from access granularity mismatch
& PCM medium \& ctrl. design
& PCM-based devices & Generalizable & F1 \\

& 9. Larger access latency and tail latency
& PCM medium \& ctrl. design
& PCM-based devices & Specific & F2, F3 \\
\bottomrule
\end{tabular}
}
\vskip 5pt
\begin{minipage}{\textwidth}
\footnotesize
\textit{Generalizable}: qualitative guidance generalizes across devices;
quantitative effects require measurement.
\textit{Specific}: device- or platform-specific properties requiring verification.
$^{*}$Also supported by same-host DDR-DRAM/CXL-DRAM/CXL-PCM comparisons.
\end{minipage}
\end{table*}

Fig.~\ref{fig:cost_model} plots $C_{\mathrm{eff}}$ against measured CXL-PCM performance retention.All-DDR expansion corresponds to a retention of 1, with its $C_{\mathrm{eff}}$ marked by a star. The shaded CXL-PCM band spans the evaluated device price range of \$5.4--\$15.3/GB; its hatched region above the DDR-DRAM reference line marks where CXL-PCM falls below all-DDR expansion in cost efficiency. Red circles denote the CXL-PCM $C_{\mathrm{eff}}$ at the midpoint price of \$10.35/GB, while blue diamonds show the corresponding CXL-DRAM $C_{\mathrm{eff}}$. For both sets of markers, eight HPC and cloud applications use retention measured under TPP-managed tiered placement, while LLM inference uses measurements from active context offloading. For workloads that achieve high performance retention on CXL-PCM (TC, ANNS, Redis, LLM), CXL-PCM is substantially more cost-efficient than both CXL-DRAM and all-DDR expansion; for FT and MG, CXL-DRAM is preferred. Under the assumed Optane-level endurance, projected five-year writes consume at most 71.8\% of the write budget across all tested workloads, requiring no additional endurance provisioning ($\hat{M}=M$). For future CXL-PMem devices with lower endurance, write-intensive workloads may enter the endurance-limited regime, increasing $C_{\mathrm{eff}}$ and shifting the corresponding curves upward.

\takeaway{4}{Under current market pricing assumptions, the cost-per-effective-GB model shows that CXL-PCM achieves lower $C_{\mathrm{eff}}$ than both CXL-DRAM and all-DDR expansion when the workload tolerates the higher access latency.}

\section{Guidelines and Discussion}
\label{sec:guidelines}

Table~\ref{tab:characteristic_categorization}  summarizes the relevant factors, applicability, and portability of each finding, distinguishing generalizable guidance from device-specific characteristics that require verification. Note that data persistence depends on the platform’s persistence domain and the required persist barriers. Whether the platform provides sufficient hold-up energy to include CPU caches in the persistence domain must therefore be verified separately.
Based on the findings (\textit{F}) in \S\ref{sec:characterization} and the takeaways (\textit{T}) from \S\ref{sec:app_eval} and \S\ref{sec:cost_model}, we distill four guidelines for CXL-based PMem systems.

\textbf{Guideline~1: Position CXL-PCM as a persistent memory tier oriented to read dominance and large capacity.} CXL-PCM fills a position that neither CXL-DRAM nor CXL-SSD can replace: it combines byte-addressable persistence, large capacity, and low per-GB cost with sub-\si{\micro\second} scale access latency. This combination favors read-dominant workloads that tolerate the additive latency overhead (\textit{F2a, F4a, T3}), where the cost model indicates superior cost efficiency over CXL-DRAM and all-DDR expansion solutions (\textit{T4}).

\textbf{Guideline~2: Retain Optane-era medium-oriented optimizations, but revise persist policies for the CXL persistence domain.} PCM medium properties, write amplification and read/write asymmetry, persist under CXL (\textit{F1, F4a}). Coarse-grained writes, sequential layouts, and \texttt{ntstore} as the preferred bulk-write primitive remain effective (\textit{F7a, T1}). However, every explicit flush on CXL-PMem becomes a cross-link transaction (\textit{F7b}), and the performance role of \texttt{clwb} reverses relative to DDR-PCM (\textit{F7c}). Batch flushes and fences while preserving ordering; omit flushes only when the persistence domain covers CPU caches, retaining required fences.

\textbf{Guideline~3: Do not treat all CXL-PCM devices as equivalent.} CXL decouples the memory controller from the host CPU, enabling medium-aware hardware optimizations that vary across implementations. Software should probe effective write granularity, sequential/random access sensitivity, concurrency scaling, and tail latency on the target platform rather than inherit these characteristics from Optane or another CXL-PCM device
(\textit{F1, F3, F4, T1b}).

\textbf{Guideline~4: Deploy CXL-PCM as a capacity tier under tiered memory management rather than a sole memory tier.} CXL-PCM's lower performance makes it unsuitable as a sole memory tier. Tiered memory management with local DRAM can maintain high application performance while enabling cost-effective capacity expansion (\textit{T2, T4}). Looking forward, tiering policies tailored to CXL-PCM's read/write asymmetry remain an open challenge for future work.

\textbf{Limitations.} 
This study evaluates a single CXL-PCM implementation. Observed behaviors may depend on its specific design, consistent with prior studies reporting device-specific variation across
CXL-DRAM products~\cite{demystifying_type3,Systematic_scale}. DDR-PCM/CXL-PCM comparisons simultaneously change the host, device, and interconnect, capturing end-to-end system differences without isolating individual component contributions. Table~\ref{tab:characteristic_categorization} classifies the applicability of these characteristics; device-specific behaviors and quantitative results require validation on the target platform. Additionally, this study covers only single-host, directly attached topologies. In switched or multi-host pooled deployments, media-level constraints would remain relevant, but additional hops and shared-resource contention could alter latency, available bandwidth, and placement decisions. Persistence guarantees would further require validating GPF coverage and recovery behavior under independent host, switch, or device failures.

\section{Related Work}
\label{sec:related_work}

\textbf{CXL type-3 device characterization.}
Prior work has extensively characterized CXL-DRAM ~\cite{demystifying_type3,exploring_cxl,Systematic_scale,cxl_interplay,cxl_dmsim}, and subsequent efforts developed CXL simulators~\cite{cxl_dmsim,cohet,xerxes_sim,mess}, tiered memory management~\cite{tpp,demystifying_type3,neomem,m5,nomad,tiered_memory}, and application-specific optimizations~\cite{lia_cxl_llm,gpu_graph_process,recomm,cxl_inmemory_db,hpc_cxl_memory}. 
CXL-SSD prototypes have also been evaluated~\cite{cmm-h1,cmm-h2}, including Samsung's CMM-H, which pairs a DRAM cache with NAND flash and differs fundamentally from PCM-based memory in both architecture and access behavior. cPMEM~\cite{cPMEM} addresses the design and implementation of an ASIC-based CXL persistent-memory system, covering media management and performance validation. In contrast, our work connects CXL-PCM access characteristics and persist-barrier costs to software and deployment decisions: we examine which persistent-memory optimizations and memory-tiering policies remain effective on CXL-PCM, evaluate it for LLM KV-cache offloading, and quantify workload-dependent cost--performance tradeoffs.

\textbf{Optane PMem characterization.}
Optane-era research established the foundational understanding of DDR-attached persistent memory~\cite{optane_empirical,optane_permabench,optane_understand,optane_buffer,optane_chara,noisy_bandwidth2}. Under CXL, however, the access path, controller location, and persistence domain change simultaneously, rendering prior conclusions and guidelines insufficient.

\section{Conclusion}
\label{sec:conclusion}
This paper presents an in-depth characterization of a real CXL-PCM device. Our measurements show that medium-related behaviors, such as granularity-induced write amplification and read/write asymmetry, persist under CXL, but the new interconnect and persistence boundary invalidate several Optane-era software assumptions. Across persistent applications, HPC and cloud applications, and LLM inference, CXL-PCM demonstrates favorable cost efficiency where large capacity, low per-GB cost, and data persistence are jointly required, a combination unmatched by CXL-DRAM or all-DDR expansion.

\section*{Acknowledgement}
We would like to thank the anonymous reviewers for their insightful and constructive feedback. This work was supported in part by the National Natural Science Foundation of China under Grants 62332021, 62672501, 62461146204 and 62572499, and in part by the Innovation Research Foundation of NUDT under Grant JS26-04.
\\
\\
\\

\balance
\bibliographystyle{IEEEtranS}
\bibliography{refs}
\section*{AI use}
The authors acknowledge the use of generative AI tools to improve the clarity and readability of the manuscript. The AI was used only for language refinement and editorial assistance. All technical contents, ideas, experimental design, and results originate from authors’ original research work. All figures were created entirely by the authors without AI assistance.

\end{document}